\documentclass[11pt]{article}

\usepackage[letterpaper,margin=1in]{geometry}
\usepackage[utf8]{inputenc}
\usepackage[T1]{fontenc}
\usepackage{amsmath,amssymb}
\usepackage{mathptmx}
\usepackage{mathtools,amsthm,bm}
\usepackage{graphicx,booktabs,etoolbox}
\usepackage{microtype}
\usepackage{placeins}
\usepackage[numbers,sort&compress]{natbib}
\usepackage[colorlinks=true,linkcolor=blue,citecolor=blue,urlcolor=blue,
  hypertexnames=false]{hyperref}

\newcommand{\onlinecite}[1]{\citenum{#1}}
\newenvironment{acknowledgments}{\section*{Acknowledgments}}{}
\makeatletter
\renewcommand\thesection{\Roman{section}}

\newcommand\arx@secfmt{\thesection.}
\newcommand\arx@subsecfmt{\Alph{subsection}.}
\renewcommand\@seccntformat[1]{%
  \ifnum\pdfstrcmp{#1}{section}=0 \arx@secfmt\quad
  \else\ifnum\pdfstrcmp{#1}{subsection}=0 \arx@subsecfmt\quad
  \else\csname the#1\endcsname\quad\fi\fi}
\g@addto@macro\appendix{%
  \renewcommand\arx@secfmt{Appendix \thesection:}%
  \renewcommand\arx@subsecfmt{\arabic{subsection}.}%
  \@addtoreset{equation}{section}%
  \setcounter{equation}{0}%
  }
\makeatother
\hypersetup{pdftitle={Leakage between quantum observable algebras},
  pdfauthor={Paolo Zanardi; J. Karson Lewis}}
\newcommand{\HH}{\mathcal H}
\newcommand{\BH}{\mathcal B(\HH)}
\newcommand{\LL}{\mathcal L}
\newcommand{\A}{\mathcal A}
\newcommand{\Ap}{\mathcal A'}
\newcommand{\B}{\mathcal B}
\newcommand{\Bp}{\mathcal B'}
\newcommand{\C}{\mathcal C}
\newcommand{\Z}{\mathcal Z}
\newcommand{\PA}{\mathbb P_{\A}}
\newcommand{\PAp}{\mathbb P_{\Ap}}
\newcommand{\PB}{\mathbb P_{\B}}
\newcommand{\PC}{\mathbb P_{\C}}
\newcommand{\Tr}{\operatorname{Tr}}
\newcommand{\TrHS}{\Tr_{\mathrm{HS}}}
\newcommand{\Id}{\mathbb I}
\newcommand{\id}{\operatorname{id}}
\newcommand{\Mat}{\operatorname{Mat}}
\newcommand{\norm}[1]{\lVert#1\rVert}

\DeclareMathOperator{\ran}{ran}
\DeclareMathOperator{\rank}{rank}
\newcommand{\AlgSet}{\mathbb A}
\newcommand{\btau}{\boldsymbol\tau}
\newcommand{\Pz}{\mathbb P_0}

\newcommand{\qo}{\perp_{\mathrm q}}
\newcommand{\Ud}{\mathrm U(d)}
\newcommand{\PZ}{\mathbb P_{\Z}}
\newcommand{\Rsp}{\mathcal R}
\newcommand{\PR}{\mathbb P_{\Rsp}}
\newcommand{\Nrm}{N(\A)}
\newcommand{\uLie}{\mathfrak u(d)}
\newcommand{\nLie}{\mathfrak n(\A)}

\newcommand{\mLie}{\mathfrak p}

\newcommand{\dist}{d_{\btau}}
\newcommand{\dU}{d_{\Ud}}

\theoremstyle{plain}
\newtheorem{theorem}{Theorem}
\newtheorem{proposition}{Proposition}

\newtheorem{corollary}{Corollary}
\theoremstyle{definition}

\theoremstyle{remark}

\begin{document}
\title{Leakage between quantum observable algebras}

\author{Paolo Zanardi$^{1,2}$ and J. Karson Lewis$^{1}$\\[4pt]
\small $^{1)}$\textit{Department of Physics and Astronomy, and Center for Quantum Information}\\
\small \textit{Science and Technology, University of Southern California, Los Angeles,}\\
\small \textit{California 90089-0484, USA}\\[2pt]
\small $^{2)}$\textit{Department of Mathematics, University of Southern California,}\\
\small \textit{Los Angeles, California 90089-2532, USA}\\[4pt]
\small (*Electronic mail: \href{mailto:zanardi@usc.edu}{zanardi@usc.edu})}
\date{}

\maketitle

\begin{abstract}
Quantum scrambling can move subsystem observables beyond their original
algebra. Using a Haar-averaged squared-commutator measure, we develop an
algebraic and geometric account of subsystem leakage. For arbitrary
finite-dimensional algebra types, we obtain the full leakage interval over
rank-one projective measurements and construct bases attaining both
endpoints. The upper endpoint determines the smallest optimal guessing
probability for a complete equiprobable orthogonal alphabet observed
through the algebra, including when perfect hiding is impossible;
pretty-good measurement bounds also control guessing for every basis.
The square root obeys a directed triangle inequality, with optimal
exponent, yielding a metric after symmetrization without collinearity
or common-type assumptions.
Locally, the quadratic leakage defines a normal homogeneous metric
with a minimum Hamiltonian cost interpretation and bounds leakage
globally along every one-parameter unitary group. We prove that forward
and backward leakage agree through fourth order, with a fifth-order
example establishing sharpness. Worked examples illustrate the formalism
through strict gaps below dimension bounds, information hiding under
collective rotations, and the response of noiseless logical observables
to local fields.

\end{abstract}

\section{Introduction}\label{sec:intro}

A quantum subsystem can be specified by its algebra of observables,
extending ordinary tensor factors to encoded degrees of freedom and
symmetry-protected sectors~\cite{Zanardi01,ZanardiLidarLloyd04}. Dynamics
preserves the subsystem when it rotates those observables within their
algebra, and moves the subsystem when observables leave it. A complete
measurement presents a related question: how closely can its rank-one
outcome projectors lie within the chosen subsystem algebra? Both questions
concern the relative position of observable algebras, but they impose
different constraints on that position.

The distinction is physical for a noiseless subsystem. Its logical
observables commute with the noise algebra, whereas a perturbation can
move them out of that commutant and make them sensitive to noise~\cite{ZanardiRasetti97,KnillLaflammeViola00,KribsLaflammePoulin05}.
An algebraic measure tests the stability of the whole observable family
without selecting an initial state, as in the Heisenberg picture of
quantum error correction~\cite{BenyKempfKribs07}. For measurement, it
quantifies how much of each outcome projector lies outside the subsystem;
it does not by itself specify measurement disturbance or an encoded-state
fidelity.

Out-of-time-order correlators diagnose quantum scrambling through squared
commutators~\cite{LarkinOvchinnikov69,HosurQiRobertsYoshida16,MSS16,Swingle18}.
Averaging over an algebra and an evolved commutant gives the algebraic
out-of-time-order correlator~\cite{AndreadakisAnandZanardi23}. The mutual
averaged non-commutativity of Ref.~\onlinecite{MAN}, evaluated on a reference
algebra's commutant and a second algebra, gives the leakage studied here.
The functional, its generator formula and its general dimension bounds
are known. We ask which leakage values are actually attainable, and how
the local response measures displacement of the subsystem.

Our focus is the general structure of algebraic leakage: its attainable
values, measurement interpretation, and local geometry. At finite
separation, we characterize saturation of the dimension bounds in terms
of quasi-orthogonality and bound deviations from it by the saturation
deficit. For an arbitrary algebra type, we determine the
full leakage interval over complete rank-one projective measurements.
The endpoint conditions involve product or maximally entangled vectors
within each sector. An explicit orthonormal basis attains the upper
endpoint simultaneously in every sector, including types for which a
quasi-orthogonal measurement algebra does not exist. These bases also
minimize the optimal guessing probability for a complete equiprobable
orthogonal alphabet observed through the reference algebra. For every
encoding basis, leakage determines the pretty-good measurement success
probability and bounds optimal guessing from both sides. We also prove
a directed triangle inequality for the square root of leakage; the
exponent $1/2$ is optimal, and symmetrization gives a metric across all
algebra types. On every fixed-type
orbit, this metric is bounded above by the intrinsic distance.

The metric theorem has specific precedents. On collinear algebras its
symmetrization coincides with a normalized subspace distance~\cite{TomeSubspace10}, including the chordal metric used for maximal
abelian algebras and mutually unbiased bases~\cite{BengtssonMUB07,ZanardiCamposVenuti18}. On subalgebras of a common
diagonal algebra, its metric property follows from the directed triangle
inequality for conditional quadratic entropy~\cite{SimoviciJaroszewicz03}. It is also a Haar-averaged analogue of
Christensen's tracial distance~\cite{Christensen79,PopaSinclairSmith04}.
The contribution here is the directed square-root triangle inequality
without collinearity or common-type assumptions, retaining the
Haar-determined sector weights.

The local result is universal cubic cancellation, with an exact example
showing that forward and backward leakage can first differ at fifth
order. Collinear leakage is already exactly even~\cite{ZanardiScrambling22}. The known quadratic scrambling rate~\cite{OperationalMereology24,mQPT} identifies a normal homogeneous
Riemannian metric on each fixed-type orbit, so standard quotient geometry
provides its geodesics and intrinsic distance. This relates the local
response to the least Hilbert--Schmidt Hamiltonian cost of moving an
algebra, with rotations preserving the subsystem removed. Subdivision
of a one-parameter unitary group upgrades the local coefficient to an
all-time quadratic upper bound for every time-independent Hamiltonian.

Several ingredients have close precedents. The weighted representation
reorganizes the generator formula~\cite{MAN,OhnoPetz09}, and the equality
analysis extends the unweighted quasi-orthogonality criterion~\cite{Weiner10}. Conditional-expectation orbits~\cite{ArgeramiStojanoff}, the geometry of maximal abelian algebras~\cite{ZanardiCamposVenuti18}, projector-displacement metrics~\cite{mQPT}, and tensor product structure geometry~\cite{TPSgeometry}
provide the geometric background. The two-sector abelian maximum and its
normalizer were studied in Ref.~\onlinecite{ZanardiLewis26}; the full-block/scalar-block
optimization here extends beyond its rank-one limit. The measurement
result extends the known factor case~\cite{MAN}: it gives both endpoints
and simultaneous basis attainment for arbitrary direct sums. The
trace-vector criterion characterizes perfect hiding~\cite{ChurchTrace11};
the guessing formula also covers types for which perfect hiding is
impossible. It fixes a complete alphabet of $d$ equiprobable orthogonal
pure states and minimizes the residual guessing probability. Private
reference-frame protocols instead optimize the number of messages
with identical observer outputs~\cite{BartlettRudolphSpekkens04}, while
resource-encoding results bound message counts under constraints on
the encoding operations~\cite{KorzekwaEncoding22}.

The explicit examples serve primarily as illustrations of this general
formalism. The full-block/scalar-block family makes an orbit-attainment
obstruction quantitative; collective rotation averaging gives a physical
instance of the information-hiding optimum. Local fields on noiseless
subsystems connect the leakage metric to perturbative stability and give
an all-time bound controlled by field inhomogeneity, while a
three-qubit calculation separates restrictions imposed by the Hamiltonian
from those imposed by the algebra type.

Section~\ref{sec:K} introduces the functional.
Section~\ref{sec:extremes} gives the exact bounds and measurement interval;
Section~\ref{sec:metric} develops the local response and geometry;
Section~\ref{sec:ns} illustrates the formalism with noiseless subsystems.
Proofs and constructions
appear in the appendices.

\section{Leakage and its weighted representation}\label{sec:K}

\subsection{Algebras, commutants, and conditional expectations}
Let $\dim\HH=d\ge2$, and let $\BH$ denote all linear operators on $\HH$.
Every unital $*$-subalgebra $\A\subseteq\BH$
has a decomposition~\cite{Takesaki}
\begin{equation}\label{eq:pair}
 \HH=\bigoplus_J\mathbb C^{n_J}\otimes\mathbb C^{d_J},\qquad
 \A=\bigoplus_J I_{n_J}\otimes\Mat(\mathbb C,d_J),\qquad
 \Ap=\bigoplus_J\Mat(\mathbb C,n_J)\otimes I_{d_J},
\end{equation}
where $\sum_Jn_Jd_J=d$ and $\Ap=\{X:[X,a]=0\ \forall a\in\A\}$.
Write $\HH_J=\mathbb C^{n_J}\otimes\mathbb C^{d_J}$ for sector $J$.
The sector projections $\Pi_J$ span the common center
$\Z=\A\cap\Ap$; write $z=\dim\Z$. The unordered multiset
$\btau=\{(n_J,d_J)\}_J$ is the \emph{type}, and
$\dim\A=\sum_Jd_J^2$, $\dim\Ap=\sum_Jn_J^2$.
Algebras of the same type form one unitary orbit, denoted
$\AlgSet(\btau)$. All dimensions of operator spaces are complex dimensions;
dimensions of manifolds and Lie algebras are real.

In a single sector, $\A$ contains all observables of the $d_J$-dimensional
factor and acts trivially on the multiplicity factor $\mathbb C^{n_J}$.
With several sectors it also contains the classical observables that
distinguish their labels. The type therefore specifies what subsystem is
being described; its position in $\BH$ specifies how that subsystem is
embedded in the physical degrees of freedom. Unitary dynamics changes
this position while preserving the type.

Use the Hilbert--Schmidt inner product $\langle X,Y\rangle=\Tr(X^\dagger Y)$,
with norm $\norm{X}_2$. The orthogonal projection $\PA$ onto $\A$ is its
trace-preserving conditional expectation~\cite{Umegaki54,Takesaki}:
\begin{equation}\label{eq:CE}
 \PA(X)=\bigoplus_J\frac{I_{n_J}}{n_J}\otimes
 \Tr_{n_J}(\Pi_JX\Pi_J).
\end{equation}
Partial traces are unnormalized. The same convention defines $\PB$ and
$\PAp$. These maps are bimodule maps, e.g.,
$\PA(aXb)=a\PA(X)b$ for $a,b\in\A$.
Write $\TrHS$ for the trace of a super-operator on $\BH$ and
$\norm{T}_{\mathrm{HS}}^2=\TrHS(T^\dagger T)$ for its squared norm.
The symbols $\Id$ and $\id$ denote the identity operator and identity map,
respectively; projection onto the scalars is $\Pz(X)=\Tr(X)\Id/d$.
Orthogonal projection has a useful interpretation here: $\PA(X)$ is the
unique element of $\A$ closest to $X$ in Hilbert--Schmidt norm. For
$a\in\A$,
\[
 \norm{X-a}_2^2=\norm{X-\PA(X)}_2^2+\norm{\PA(X)-a}_2^2.
\]
The residual $X-\PA(X)$ is thus exactly the component of the observable
that cannot be represented within the chosen algebra.

\subsection{Definition and representation}
For an ordered pair $(\A,\B)$ define~\cite{MAN}
\begin{equation}\label{eq:Kdef}
 K(\A,\B)=\frac1{2d}\mathbb E_{V\in\mathrm U(\Ap),\,W\in\mathrm U(\B)}
                    \norm{[V,W]}_2^2,
\end{equation}
with independent normalized Haar measures. This is the mutual averaged
non-commutativity at $(\Ap,\B)$, equivalently $S(\B\mid\A)$ in
the conditional notation of Ref.~\onlinecite{MAN}. Averaging first over
$V\in\mathrm U(\Ap)$ gives the equivalent distance formula
\begin{equation}\label{eq:Kresidual}
 K(\A,\B)=\mathbb E_{W\in\mathrm U(\B)}
       \norm{W-\PA(W)}_{2,\tau}^2
 =\frac1d\mathbb E_{W\in\mathrm U(\B)}\norm{W-\PA(W)}_2^2,
\end{equation}
where $\tau=\Tr/d$ and $\norm X_{2,\tau}^2=\tau(X^\dagger X)$.
Thus $K(\A,\B)$ is the mean squared distance, in normalized
Hilbert--Schmidt norm, from a Haar-random unitary of $\B$ to $\A$.
This follows because Haar averaging conjugation over $\mathrm U(\Ap)$
is the orthogonal projection $\PA$; see Appendix~\ref{app:K}.
In particular, $K(\A,\B)=0$ precisely when $\B\subseteq\A$.
It is jointly invariant under unitary conjugation.
Symmetry of the squared-commutator average gives
\begin{equation}\label{eq:dual}
 K(\A,\B)=K(\Bp,\Ap).
\end{equation}
This commutant duality does not assert symmetry under exchanging $\A$ and $\B$.
The use of the commutant tests membership rather than mutual commutativity
of the two algebras: observables inside $\A$ can fail to commute with one
another, but all commute with $\Ap$. The unitary average supplies a
state-independent sampling convention for this test.

The sector weights enter through the following representation. If $\B$ has
type $\{(n_L^{\B},d_L^{\B})\}$, set
\begin{equation}\label{eq:cB}
 c_{\B}=\sum_L\frac{n_L^{\B}}{d_L^{\B}}\Pi_L^{\B},\qquad
 W_{\B}(X)=c_{\B}\PB(X).
\end{equation}
Then
\begin{equation}\label{eq:Ktrace}
 K(\A,\B)=1-\frac1d\TrHS(\PA W_{\B})
          =\frac1d\TrHS[(\id-\PA)W_{\B}].
\end{equation}
Here $W_{\B}$ is a positive super-operator of trace $d$, with range $\B$,
and also a completely positive map: $W_{\B}(X)=c_{\B}^{1/2}\PB(X)c_{\B}^{1/2}$.
Explicitly, it is the orthonormal-basis twirl of the commutant,
\[
 W_{\B}(X)=\sum_\alpha u_\alpha X u_\alpha^\dagger,
 \qquad \{u_\alpha\}\text{ an orthonormal basis of }\Bp
\]
for the unnormalized Hilbert--Schmidt inner product
[Ref.~\onlinecite{OhnoPetz09}, Proposition~1].
Equation~\eqref{eq:cB} collects its central weights, while
Eq.~\eqref{eq:Ktrace} rewrites the generator formula of
Ref.~\onlinecite{MAN}, Proposition~2(ii). It need not preserve trace.
Appendix~\ref{app:K} derives Eq.~\eqref{eq:Ktrace} directly from the Haar
average. The representation is intrinsic and makes the different roles of
the two arguments explicit: projection onto $\A$, weighted sampling of $\B$.
In particular, the weights are fixed by the Haar average, not chosen to
fit a geometry. Replacing $W_{\B}$ by the unweighted projector $\PB$
would generally change the relative contributions of the sectors.

For calculations, an algebra of type $\{(n_J,d_J)\}$ has canonical generators
\begin{equation}\label{eq:kbasis}
 e_{J,pq}=d_J^{-1/2}I_{n_J}\otimes|p\rangle\langle q|,
 \qquad 1\le p,q\le d_J,
\end{equation}
supported on sector $J$. If $\{k_\alpha\}$ are these generators for $\B$
and $\{f_\gamma\}$ those for $\Ap$, the equivalent formulas are
\begin{equation}\label{eq:Kcomm}
 K(\A,\B)=\frac1d\sum_\alpha\norm{(\id-\PA)k_\alpha}_2^2
          =\frac1{2d}\sum_{\gamma,\alpha}\norm{[f_\gamma,k_\alpha]}_2^2.
\end{equation}
The generators have total squared norm $d$. Thus leakage is the fraction
of this canonical weight lying outside the reference algebra. For two
complete measurement bases it reduces to
$1-d^{-1}\sum_{i,j}|\langle i|\widetilde j\rangle|^4$~\cite{MAN,ZanardiCamposVenuti18}.

When all ratios $n_J/d_J$ coincide, the type is called \emph{collinear}~\cite{ZanardiScrambling22,MAN}, or \emph{homogeneously balanced} in Ref.~\onlinecite{Weiner10}. Then $c_{\A}=\rho\Id$ with
$\rho=\dim\Ap/d=d/\dim\A$. For two collinear algebras of the
same algebra dimension, even if their types differ, one has
[Ref.~\onlinecite{MAN}, Proposition~5(ii)],
\begin{equation}\label{eq:chordal}
 K(\A,\B)=\frac{\rho}{2d}\norm{\PA-\PB}_{\mathrm{HS}}^2.
\end{equation}
For collinear $\A,\B$, not necessarily of the same type, Weiner's
Theorem~4.2~\cite{Weiner10} gives
$c(\Ap,\Bp)=d^2c(\A,\B)/(\dim\A\dim\B)$, where
$c(\A,\B)=\TrHS(\PA\PB)$; this is consistent with
Eq.~\eqref{eq:dual}. For general types the weights cannot be discarded.
When at least one of $\A$ and $\B$ is collinear, the estimation protocols
of Ref.~\onlinecite{MAN}, Propositions~6 and~7, apply to
$K(\A,\B)=S(\Ap:\B)$, using symmetry of the mutual averaged
non-commutativity $S$ to place the collinear algebra first if necessary.
Their implementation assumes access to the corresponding conditional
expectation channels. For a general pair, those unweighted protocol
formulas require modification to retain the central weights.

Throughout the paper we use the orbit convention
\begin{equation}\label{eq:fdef}
 f_{\A}(U):=K(\A,U\A U^\dagger).
\end{equation}
In the convention of Ref.~\onlinecite{AndreadakisAnandZanardi23}, this is
$G_{\Ap}(U)$, the algebraic OTOC associated with $\Ap$.
Equation~\eqref{eq:dual} and unitary invariance give
$f_{\A}(U)=f_{\Ap}(U^\dagger)$; in particular their orbit maxima agree.
This connects the static containment measure to quantum scrambling.

\subsection{A metric from directed leakage}\label{sec:leakagemetric}
The asymmetry of $K$ records directed containment. Its square root
nevertheless satisfies a triangle inequality, without a common-type
assumption.
\begin{theorem}[Directed triangle inequality and leakage metric]\label{thm:leakagemetric}
For any three unital $*$-subalgebras of $\BH$,
\begin{equation}\label{eq:directedtriangle}
 \sqrt{K(\A,\C)}\le\sqrt{K(\A,\B)}+\sqrt{K(\B,\C)}.
\end{equation}
Consequently,
\begin{equation}\label{eq:leakagemetric}
 \delta_K(\A,\B):=\max\{\sqrt{K(\A,\B)},\sqrt{K(\B,\A)}\}
\end{equation}
is a metric on the set of all unital $*$-subalgebras of $\BH$.
It is invariant under joint unitary conjugation and under taking
commutants of both arguments.
\end{theorem}

The proof uses a contraction property of the canonical generators.
If $e_\gamma$ are those of $\C$, then
\begin{equation}\label{eq:projectedgeneratorbound}
 \sum_\gamma\norm{(\id-\PA)\PB(e_\gamma)}_2^2\le dK(\A,\B).
\end{equation}
Decomposing each generator into its projection onto $\B$ and its
orthogonal remainder, followed by Minkowski's inequality, proves
Eq.~\eqref{eq:directedtriangle}. Appendix~\ref{app:K} proves the
contraction and checks the metric axioms.

\emph{Optimality of the square-root exponent.}
The exponent $1/2$ cannot be increased in a triangle inequality valid
for all algebra pairs. For the qubit MASAs
$\A_\theta=\operatorname{span}\{I,\cos\theta\,\sigma_z+
\sin\theta\,\sigma_x\}$, Eq.~\eqref{eq:masaforms} gives
\begin{equation}\label{eq:qubitexponent}
 K(\A_\theta,\A_\phi)=\tfrac12\sin^2(\theta-\phi).
\end{equation}
For the triple $\A_0,\A_\alpha,\A_{2\alpha}$ and any $p>0$,
\[
 \frac{K(\A_0,\A_{2\alpha})^p}
 {K(\A_0,\A_\alpha)^p+K(\A_\alpha,\A_{2\alpha})^p}
 =\frac{(4\cos^2\alpha)^p}{2}
 \longrightarrow 2^{2p-1}\qquad(\alpha\to0).
\]
For every $p>1/2$, this exceeds one for sufficiently small nonzero
$\alpha$. The example is symmetric, so it also rules out a metric
obtained by symmetrizing $K^p$. Conversely, for $0<p\le1/2$,
Eq.~\eqref{eq:directedtriangle} and
$(x+y)^{2p}\le x^{2p}+y^{2p}$ prove the directed triangle inequality
for $K^p$.

\emph{Collinear algebras and subspace distance.}
For collinear $\A,\B$ of arbitrary dimensions $r=\dim\A$ and
$s=\dim\B$, Eq.~\eqref{eq:Ktrace} gives
\begin{equation}\label{eq:metriccollinear}
 \delta_K(\A,\B)^2
 =1-\frac{\TrHS(\PA\PB)}{\max\{r,s\}}.
\end{equation}
This is the normalized subspace distance of Ref.~\onlinecite{TomeSubspace10},
Eq.~(14), applied to the real spaces of Hermitian elements of the
algebras; their real dimensions are $r,s$. For equal dimensions it is
the scaled projector distance in Eq.~\eqref{eq:chordal}, even when the
types differ. For MASAs, $\delta_K=D_c/\sqrt d$ in the chordal
normalization of Ref.~\onlinecite{BengtssonMUB07}, Eqs.~(18)--(19), equivalently
$\delta_K=\norm{\PA-\PB}_{\mathrm{HS}}/\sqrt{2d}$~\cite{ZanardiCamposVenuti18}.

\emph{Comparison with Christensen's tracial distance.}
Christensen's distance~\cite{Christensen79}, in the formulation of
Ref.~\onlinecite{PopaSinclairSmith04}, Eq.~(6.48), is
\begin{equation}\label{eq:christensen}
 d_C(\A,\B)=\max\bigl\{
 \norm{(\id-\PA)\PB}_{\infty\to2,\tau},
 \norm{(\id-\PB)\PA}_{\infty\to2,\tau}\bigr\}.
\end{equation}
Here the induced norm has operator norm on its input and normalized
Hilbert--Schmidt norm on its output. Bounding the Haar average in
Eq.~\eqref{eq:Kresidual} by the supremum gives
\begin{equation}\label{eq:christensencomparison}
 \sqrt{K(\A,\B)}\le\norm{(\id-\PA)\PB}_{\infty\to2,\tau},
 \qquad \delta_K(\A,\B)\le d_C(\A,\B).
\end{equation}
The directed norm is equivalently the supremum of the same residual
over unitaries in $\B$: its unit ball is their convex hull. The
inequality can be strict. For $\A=\mathbb C\Id$ and a MASA $\B$,
$\delta_K(\A,\B)=\sqrt{1-1/d}$ whereas $d_C(\A,\B)=1$;
a trace-zero unitary in $\B$ attains the latter value.

\emph{Classical specialization.}
If $\A,\B$ lie in a common diagonal algebra, they correspond to
partitions $A=\{A_i\}$ and $B=\{B_j\}$ of $d$ points. Writing
$a_i=|A_i|$ and $n_{ij}=|A_i\cap B_j|$, Eq.~\eqref{eq:Kcomm} becomes
\begin{equation}\label{eq:classicalgini}
 K(\A,\B)=\sum_i\frac{a_i}{d}
   \left[1-\sum_j\left(\frac{n_{ij}}{a_i}\right)^2\right]
 =H_2(B\mid A),
\end{equation}
the conditional quadratic (Gini) entropy with ordinary conditioning
weights~\cite{SimoviciJaroszewicz02,SimoviciJaroszewicz03}.
Corollary~2.12 of Ref.~\onlinecite{SimoviciJaroszewicz03} gives a directed
triangle inequality for $H_2$ itself. Consequently the maximum of the
two directed entropies is a partition metric, and $\delta_K$ is its
square root. Thus the metric property in this specialization follows
from that stronger classical result. The common-diagonal hypothesis is
essential here; individually abelian algebras need not be jointly
diagonalizable.

\emph{A non-collinear comparison.}
The unweighted projector distance is a metric on arbitrary algebras~\cite{ZanardiScrambling22}, but generally differs from $\delta_K$.
For $d=4$, let $\A=\Mat(\mathbb C,2)\oplus\mathbb C I_2$ in the
ordered basis $e_1,\ldots,e_4$. Let $\B$ be its conjugate under the
block swap and $\C$ its conjugate under the permutation of $e_2,e_3$.
All three have the same
non-collinear type. Put
$D_P(\A,X)=\norm{\PA-\mathbb P_X}_{\mathrm{HS}}/\sqrt{10}$.
The block conditional expectations and Eq.~\eqref{eq:Ktrace} give
\begin{equation}\label{eq:metricnoncollinear}
 \begin{array}{c|cc}
 X&\delta_K(\A,X)^2&D_P(\A,X)^2\\ \hline
 \B&3/8&3/5\\
 \C&7/16&11/20
 \end{array}
\end{equation}
Their squared ratios are $5/8$ and $35/44$, so no constant rescaling
identifies the metrics even on this single orbit. Theorem~\ref{thm:leakagemetric}
therefore extends the metric construction beyond the established
collinear and common-diagonal cases. Section~\ref{sec:metric} relates
its restriction to each orbit to the intrinsic Riemannian distance.

\section{Sharp bounds and attainable extrema}\label{sec:extremes}

The dimension bounds constrain leakage, but do not determine which
values can actually be reached. We characterize their equality conditions
and determine the complete-measurement interval for arbitrary types.
An exactly solvable orbit family illustrates how algebraic structure can
obstruct attainment.
Call $\A$ and $\B$ \emph{quasi-orthogonal}, written $\A\qo\B$, when
$\PA\PB=\Pz$, equivalently when their traceless subspaces are
Hilbert--Schmidt orthogonal~\cite{Popa83,Petz07,Weiner10}.

\begin{theorem}[Dimension bounds and equality]\label{thm:bound}
For any pair of unital $*$-algebras,
\begin{equation}\label{eq:bound}
 0\le K(\A,\B)\le1-\frac{\max\{\dim\A,\dim\Bp\}}{d^2}<1.
\end{equation}
The lower equality is equivalent to $\B\subseteq\A$. The two upper
bounds have the separate equality conditions
\begin{align}\label{eq:boundeq}
 K(\A,\B)=1-\dim\Bp/d^2&\quad\Longleftrightarrow\quad\A\qo\B,\nonumber\\
 K(\A,\B)=1-\dim\A/d^2&\quad\Longleftrightarrow\quad\Bp\qo\Ap.
\end{align}
\end{theorem}

The inequalities are those of Ref.~\onlinecite{MAN}. For collinear $\B$,
$K(\A,\B)=1-(\dim\Bp/d^2)c(\A,\B)$, so its first upper equality
is Weiner's criterion $c(\A,\B)=1\Longleftrightarrow\A\qo\B$~\cite{Weiner10}. The same positivity argument extends this criterion
to the weighted, non-collinear case. Indeed,
$\PA\succeq\Pz$ and $W_{\B}\succeq0$ imply
\[
 \TrHS(\PA W_{\B})\ge\TrHS(\Pz W_{\B})
 =\frac{\Tr c_{\B}}d=\frac{\dim\Bp}{d}.
\]
For clarity, equality in this trace inequality follows from positivity:
with $E=\PA-\Pz\succeq0$,
$\TrHS(EW_{\B})=\norm{E^{1/2}W_{\B}^{1/2}}_{\mathrm{HS}}^2$.
It vanishes exactly when $EW_{\B}=0$. Since $W_{\B}$ has
range $\B$, this says that $\PA(b)=\Tr(b)I/d$ for every $b\in\B$,
which is $\A\qo\B$. Commutant duality proves the other
bound and equality condition. This also proves Theorem~\ref{thm:bound}.
The scalar component is shared by all unital algebras and cannot leak.
Saturation requires that no further component be retained in the relevant
algebra pair. Whether such an arrangement exists is an embedding question,
not a consequence of dimension counting alone.

\begin{proposition}[Quantitative near-saturation]\label{prop:nearsaturation}
Define the deficit from the first upper bound in
Eq.~\eqref{eq:boundeq} and the extremal sector weights of $\B$ by
\begin{equation}\label{eq:deficit}
 \Delta_{\A,\B}:=1-\frac{\dim\Bp}{d^2}-K(\A,\B),\qquad
 \omega_{\min}^{\B}:=\min_L\frac{n_L^{\B}}{d_L^{\B}},\qquad
 \omega_{\max}^{\B}:=\max_L\frac{n_L^{\B}}{d_L^{\B}}.
\end{equation}
With $c(\A,\B)=\TrHS(\PA\PB)$,
\begin{equation}\label{eq:deficitbounds}
 \frac{\omega_{\min}^{\B}}{d}\bigl[c(\A,\B)-1\bigr]
 \le\Delta_{\A,\B}\le
 \frac{\omega_{\max}^{\B}}{d}\bigl[c(\A,\B)-1\bigr].
\end{equation}
Moreover,
\begin{equation}\label{eq:privacybound}
 \norm{(\PA-\Pz)\PB}_{2\to2}
 \le\sqrt{c(\A,\B)-1}
 \le\sqrt{\frac{d\,\Delta_{\A,\B}}{\omega_{\min}^{\B}}}.
\end{equation}
Here $\norm{T}_{2\to2}:=\sup_{X\ne0}\norm{T(X)}_2/\norm X_2$
is the norm induced by the Hilbert--Schmidt matrix norm.
\end{proposition}
\begin{proof}
Set $E=\PA-\Pz$, an orthogonal projection. The weighted representation
gives $d\Delta_{\A,\B}=\TrHS(EW_{\B})$, while
\[
 \omega_{\min}^{\B}\PB\preceq W_{\B}
 \preceq\omega_{\max}^{\B}\PB.
\]
Taking the trace against $E\succeq0$ and using
$\TrHS(E\PB)=c(\A,\B)-1$ proves Eq.~\eqref{eq:deficitbounds}.
Finally, $\norm{E\PB}_{\mathrm{HS}}^2=\TrHS(E\PB)$ and
$\norm{E\PB}_{2\to2}\le\norm{E\PB}_{\mathrm{HS}}$ prove
Eq.~\eqref{eq:privacybound}.
\end{proof}
Thus near-saturation forces approximate quasi-orthogonality and relative
privacy in the induced Hilbert--Schmidt norm~\cite{KribsApproxPrivacy21}.
Explicitly, for $b\in\B$,
$\norm{\PA(b)-\Tr(b)I/d}_2\le
\sqrt{d\Delta_{\A,\B}/\omega_{\min}^{\B}}\,\norm b_2$.
The constants depend on the algebra type; no diamond-norm bound is
asserted. The deficit refers to the first upper bound separately, which
need not be the tighter or attainable bound. Applying the same result
to $(\Bp,\Ap)$ treats the other upper bound by commutant duality.

\subsection{Resolving a subsystem with a complete measurement}\label{sec:masa}
Unitary evolution compares different positions of the same subsystem.
Choosing a measurement raises a complementary question: can a complete
measurement resolve the full physical Hilbert space while using only
observables of that subsystem? A complete measurement here means a
rank-one projective measurement on $\HH$. Its outcome projectors generate
an algebra that can be compared with $\A$ even when their types differ.

Such a measurement generates a maximal abelian subalgebra
(MASA), $\B=\operatorname{span}\{P_i\}_{i=1}^d$ with
$P_i=|i\rangle\langle i|$ for an orthonormal basis. In this case
$W_{\B}=\PB$ is dephasing in that basis, and
\begin{equation}\label{eq:masaforms}
 K(\A,\B)=1-\frac1d\sum_i\norm{\PA(P_i)}_2^2
          =\frac1d\sum_i\norm{P_i-\PA(P_i)}_2^2.
\end{equation}
This is the average squared distance of the outcome projectors from the
subsystem's observable algebra. Its minimum asks how much access to
observables outside the subsystem is unavoidable; its maximum asks how
far a complete measurement can lie from that algebra. The quantity
compares measurement observables, rather than specifying their
state disturbance, which would require an analysis of the measurement
instrument. The factor case is known~\cite{MAN}; the following result gives
both endpoints and their attainment for arbitrary types.

\begin{theorem}[Measurement interval]\label{thm:masarange}
For $\A$ of type $\{(n_J,d_J)\}_J$, the values of $K(\A,\B)$ over all
MASAs $\B$ form the closed interval $[m_{\A},M_{\A}]$, where
\begin{equation}\label{eq:masarange}
 m_{\A}=1-\frac1d\sum_Jd_J,\qquad
 M_{\A}=1-\frac1{d^2}\sum_Jd_J\max\{n_J,d_J\}.
\end{equation}
The minimum is attained exactly by bases whose vectors each lie in a
single sector and are product vectors there. The maximum is attained
exactly by bases satisfying, for every vector $|i\rangle$ and sector $J$,
$\norm{\Pi_J|i\rangle}^2=n_Jd_J/d$, with each normalized sector component
maximally entangled between $\mathbb C^{n_J}$ and $\mathbb C^{d_J}$:
its Schmidt rank is $r_J=\min\{n_J,d_J\}$ and its nonzero Schmidt
coefficients are equal. Both kinds of basis exist for every type.
The endpoints coincide if and only if the algebra is scalar or full, giving
$1-1/d$ and $0$, respectively.
\end{theorem}

The proof combines reduced-purity bounds with an orthonormal basis attaining
them simultaneously in every sector (Appendix~\ref{app:measurements}).
This simultaneous construction establishes sharpness; continuity on the
connected measurement orbit fills the interval between the endpoints.

The lower endpoint expresses an obstruction to complete resolution
\emph{within} the subsystem. For $\A=I_n\otimes\Mat(\mathbb C,m)$ it is
$m_{\A}=1-1/n$. Every nonzero projection in $\A$ has rank at least $n$,
so a rank-one measurement must resolve degrees of freedom that $\A$
does not describe. This does not prevent measuring the subsystem itself:
the higher-rank projectors $I_n\otimes|j\rangle\langle j|$ belong to
$\A$ and give a complete measurement of its $m$-dimensional factor.
For general types, $\A$ contains a complete rank-one measurement of
$\HH$ precisely when all $n_J=1$, equivalently $m_{\A}=0$.

At the upper endpoint, equal sector weights and maximal entanglement
minimize the retained reduced purities. When the endpoint is
$1-1/d$, the measurement is quasi-orthogonal to $\A$. Then
$\PA(P_i)=I/d$, and any density operator $\rho\in\A$, with $\Tr\rho=1$, satisfies
\begin{equation}\label{eq:measurementuniform}
 \Tr(\rho P_i)=\Tr[\rho\PA(P_i)]=\frac1d.
\end{equation}
Such a measurement cannot distinguish states in this family. The
restriction $\rho\in\A$ matters: for a single factor it means
$\rho=I_n/n\otimes\rho_{\rm sub}$, so no analogous independence is
asserted for an arbitrary state of the unobserved factor. A maximizing
measurement need not have this uniform-outcome property for every type.
Indeed,
\begin{equation}\label{eq:masamaxbound}
 M_{\A}\le\min\{1-1/d,\,1-\dim\A/d^2\},
\end{equation}
with equality in the first bound exactly when $n_J\ge d_J$ in every
sector, and in the second exactly when $d_J\ge n_J$ in every sector.
A unit vector $|v\rangle$ is a \emph{trace vector} for $\A$ if
$\langle v|a|v\rangle=\Tr(a)/d$ for every $a\in\A$, equivalently
$\PA(|v\rangle\langle v|)=I/d$: measurements in $\A$ cannot distinguish
its pure state from $I/d$. Pereira's theorem [Ref.~\onlinecite{ChurchTrace11},
Theorem~2] equates $n_J\ge d_J$ in every sector with existence of a trace
vector and of an orthonormal trace-vector basis. Our construction attains
the upper endpoint even when this criterion fails.

\subsection{Optimal hiding of an orthogonal alphabet}\label{sec:guessing}
Encode a uniformly distributed label $i\in\{1,\ldots,d\}$ in the orthonormal
states defining $\B$, and restrict the observer's POVM effects to $\A$.
The optimal single-copy guessing probability is
\begin{equation}\label{eq:guessdef}
 p_{\rm guess}(\A,\B):=
 \max_{\substack{E_i\in\A,\ E_i\ge0\\\sum_iE_i=I}}
 \frac1d\sum_i\Tr(E_iP_i).
\end{equation}
Equivalently, the observer receives $\rho_i=\PA(P_i)$ and uses any POVM:
applying $\PA$ to its effects preserves all outcome probabilities.

\begin{corollary}[Optimal orthogonal encoding]\label{cor:guessing}
Over all complete orthonormal encodings,
\begin{equation}\label{eq:guessminimum}
 \min_{\B}p_{\rm guess}(\A,\B)
 =1-M_{\A}=\frac1{d^2}\sum_Jd_J\max\{n_J,d_J\}.
\end{equation}
The minimizers are exactly the maximizing bases of
Theorem~\ref{thm:masarange}.
\end{corollary}
\begin{proof}
Since $\sum_i\rho_i=I$, the pretty-good measurement~\cite{BarnumKnill02} has effects $E_i=\rho_i$, with success probability
\begin{equation}\label{eq:guessPGM}
 p_{\rm PGM}=\frac1d\sum_i\Tr(\rho_i^2)=1-K(\A,\B).
\end{equation}
Thus $p_{\rm guess}\ge p_{\rm PGM}\ge1-M_{\A}$ for every basis.
At a maximizing basis, put $r_J=\min\{n_J,d_J\}$. Its reduced states obey
$\rho_i|_{\HH_J}=[d_J/(d r_J)]I_{n_J}\otimes Q_{iJ}$, where $Q_{iJ}$ is
a rank-$r_J$ projection. Consequently
\[
 \rho_i\le C:=\sum_J\frac{d_J}{d r_J}\Pi_J,
 \qquad
 \frac1d\sum_i\Tr(E_i\rho_i)\le\frac{\Tr C}{d}=1-M_{\A}
\]
for every POVM. This proves attainment and optimality. Conversely, attaining
the minimum forces $K(\A,\B)=M_{\A}$ in the preceding lower bound.
\end{proof}
For every complete orthonormal encoding with uniform priors, the
Barnum--Knill inequality~\cite{BarnumKnill02}
$p_{\rm PGM}\ge p_{\rm guess}^2$, together with
$p_{\rm guess}\ge p_{\rm PGM}$ and Eq.~\eqref{eq:guessPGM}, gives
\begin{equation}\label{eq:guessbounds}
 1-K(\A,\B)\le p_{\rm guess}(\A,\B)
 \le\sqrt{1-K(\A,\B)}.
\end{equation}
The PGM effects $\rho_i=\PA(P_i)$ lie in $\A$, and the unrestricted
optimum for the states $\rho_i$ equals Eq.~\eqref{eq:guessdef}, so the
inequality applies to the restricted observer without further assumptions.
In this setting the upper bound also follows directly from
Hilbert--Schmidt Cauchy--Schwarz: for any POVM,
\[
 \left[\frac1d\sum_i\Tr(E_i\rho_i)\right]^2
 \le\frac1d\sum_i\Tr(E_i\rho_i^2)
 \le\frac1d\sum_i\Tr(\rho_i^2)=p_{\rm PGM},
\]
where $\sum_i\Tr E_i=d$ and $0\le E_i\le I$ were used.
Equation~\eqref{eq:guessPGM} is an identity for every basis; equality
between $p_{\rm PGM}$ and $p_{\rm guess}$ is not asserted away from the
optimum. Perfect hiding,
$p_{\rm guess}=1/d$, recovers the trace-vector criterion~\cite{ChurchTrace11}; Eq.~\eqref{eq:guessminimum} also quantifies the
unavoidable guessing advantage when that criterion fails.

To illustrate Corollary~\ref{cor:guessing} in a physical setting, consider
four qubits under complete collective rotation averaging, $\mathcal E(\rho)=\int_{\mathrm{SU}(2)}dU\,
U^{\otimes4}\rho(U^\dagger)^{\otimes4}$, with normalized Haar measure.
This is $\mathbb P_{\LL}$ for the noiseless logical algebra $\LL$, of types
$(n_J,d_J)=(1,2),(3,3),(5,1)$ in the total-spin sectors $J=0,1,2$.
Private communication under such averaging is established~\cite{BartlettRudolphSpekkens04,ChurchTrace11}. Here a complete encoding of
16 equiprobable orthogonal messages has the sharp residual guessing probability
\begin{equation}\label{eq:fourqubitguess}
 \min_{\B}p_{\rm guess}(\LL,\B)
 =\frac{4+9+5}{256}=\frac9{128}=\frac1{16}+\frac1{128}.
\end{equation}
The construction in Appendix~\ref{app:measurements} attains this value.
Its sector weights are $1/8,9/16,5/16$, and its spin-1 components are
maximally entangled between spin and multiplicity. The output states are
$\rho_i=\tfrac18|s_i\rangle\langle s_i|\oplus I_9/16\oplus I_5/16$,
with unit vectors $|s_i\rangle$ in the two-dimensional singlet sector.
All surviving label dependence lies in this logical qubit, which collective
rotations leave unchanged. Equation~\eqref{eq:fourqubitguess} quantifies
the best achievable hiding of a complete alphabet, with unrestricted
decoding after the channel.

\subsection{Orbit attainment and an exact obstruction}
\begin{proposition}[Orbit bound]\label{prop:extTau}
On the orbit of $\A$, the minimum leakage is zero only at $\A$, and
\begin{equation}\label{eq:Gbound}
 \max_{U\in\Ud}f_{\A}(U)\le
 1-\frac{\max\{\dim\A,\dim\Ap\}}{d^2}.
\end{equation}
Equality holds if and only if the lower-dimensional member of
$(\A,\Ap)$ admits a quasi-orthogonal unitary conjugate of itself.
If the dimensions coincide, either member may be used. A necessary
condition for equality is
\begin{equation}\label{eq:counting}
 \min\{\dim\A,\dim\Ap\}\le d.
\end{equation}
In particular, the bound is attained whenever $\A$ or $\Ap$ is abelian.
\end{proposition}

The criterion follows from Eq.~\eqref{eq:boundeq} and commutant duality.
Condition~\eqref{eq:counting} is the elementary counting condition for
quasi-orthogonal pairs~\cite{Weiner10}: if $\C\qo\mathcal D$, the
products $\sqrt d\,c_id_j$ of orthonormal bases of $\C$ and $\mathcal D$
are orthonormal, so $\dim\C\dim\mathcal D\le d^2$; for a conjugate of the
lower-dimensional member this is Eq.~\eqref{eq:counting}.
For an abelian algebra, coarse-graining a pair of mutually unbiased bases
constructs the required conjugate, extending the anti-correlator construction
of Ref.~\onlinecite{ZanardiScrambling22}. Details are in
Appendix~\ref{app:extremes}. For two abelian sectors of ranks $d_+,d_-$ this gives
$2d_+d_-/d^2=(1-\tau^2)/2$, with $\tau=(d_+-d_-)/d$, recovering
Ref.~\onlinecite{ZanardiLewis26}. Equal-size complementary factors also attain
the bound: $\Mat(\mathbb C,m)\otimes I_m$ and $I_m\otimes\Mat(\mathbb C,m)$
are quasi-orthogonal.

The following family illustrates how the general attainment criterion
detects structural limits on leakage. Its exact maximum and maximizing
principal angles make the obstruction quantitative.
\begin{proposition}[Full matrix block and scalar block]\label{prop:eightthirteen}
Let $\A=\Mat(\mathbb C,a)\oplus\mathbb C I_b$, with $a,b\ge1$ and
$d=a+b$. Put $m=\min\{a,b\}$ and $M=\max\{a,b\}$. Then
\begin{equation}\label{eq:eightthirteen}
 \max_U f_{\A}(U)=\frac{4m^2M}{(m+M)(m^2+2mM+1)}.
\end{equation}
Let $\Pi$ project onto the full matrix block. The maximum is attained
exactly when the $m$ variable principal angles $\varphi_k$ between
$\ran\Pi$ and $U\ran\Pi$ satisfy
\begin{equation}\label{eq:anglesmax}
 \cos^2\varphi_k=\frac{1+m^2}{m^2+2mM+1}.
\end{equation}
If $a>b$, the remaining $a-b$ angles are forced to be zero. This
characterizes the maximizers through their angle data; $U$ itself is
determined only up to left and right multiplication by $N(\A)$.
\end{proposition}

The principal angles are defined by the singular values
$\cos\varphi_k$ of the projection between the two subspaces. Their squared
cosines reduce the optimization to a quadratic function
(Appendix~\ref{app:extremes}). The gap between Eq.~\eqref{eq:Gbound} and
the exact maximum is
\begin{equation}\label{eq:gap}
 \frac{m^4-1}{(m+M)^2(m^2+2mM+1)}.
\end{equation}
It is positive precisely when $m\ge2$. For $m=1$ the maximum
$2M/(M+1)^2$ is the rank-one-sector case of Ref.~\onlinecite{ZanardiLewis26}.
The entire full-block/scalar-block family is exactly even:
$f_{\A}(U)=f_{\A}(U^\dagger)$, since its retained weight depends only
on principal angles, which are unchanged under unitary inversion. The smallest case is
$\A=\Mat(\mathbb C,2)\oplus\mathbb C I_2$ at $d=4$:
$\max f_{\A}=8/13<11/16$, attained at
$\cos^2\varphi_1=\cos^2\varphi_2=5/13$.
For $d\le3$, every algebra or its commutant is abelian, so this is the
smallest possible failure of orbit attainment of the dimension bound.
Up to commutant duality, $\{(1,2),(2,1)\}$ is the only non-collinear
type at $d=4$ with neither member abelian.

Non-attainment itself has a short rank proof for every $m\ge2$.
Up to unitary equivalence, the lower-dimensional member of $(\A,\Ap)$ is
$\C=\Mat(\mathbb C,m)\oplus\mathbb C I_M$. If
$\C\qo U\C U^\dagger$, any rank-one projection $q$ in the full matrix
block of $U\C U^\dagger$ would satisfy $\PC(q)=I/d$. If $\Pi_m$ projects
onto the full matrix block of $\C$, compression gives
$\Pi_m q\Pi_m=\Pi_m/d$, which is impossible: the left side has rank at
most one and the right side has rank $m$. Equivalently, such a $q$ would
define a trace vector for $\C$, contrary to the criterion recalled in
Sec.~\ref{sec:masa}. Dimension counting already excludes attainment when
$m^2+1>m+M$, including $(m,M)=(2,2)$; the rank argument also covers
$M\ge m^2-m+1$, where counting is silent. Proposition~\ref{prop:eightthirteen}
determines the exact maximum, the size of the gap, and every maximizing
angle configuration.

For orientation, the Haar average of $f_{\A}$ over
$\Ud$ is $(1-\dim\A/d^2)(1-\dim\Ap/d^2)/(1-d^{-2})$ [Ref.~\onlinecite{MAN},
Eq.~(12)], which for $\Mat(\mathbb C,2)\oplus\mathbb C I_2$ equals
$121/240\approx0.504$, below the maximum $8/13\approx0.615$ and the
bound $11/16$.

For this $d=4$ algebra the measurement interval is
$[1/4,5/8]$, distinct from its same-type orbit range $[0,8/13]$.
These two optimizations probe different constraints on the same reference
subsystem: its possible unitary displacements and its compatibility with
complete measurement algebras.

\begin{figure}[tbp]
\centering
\includegraphics[width=\textwidth]{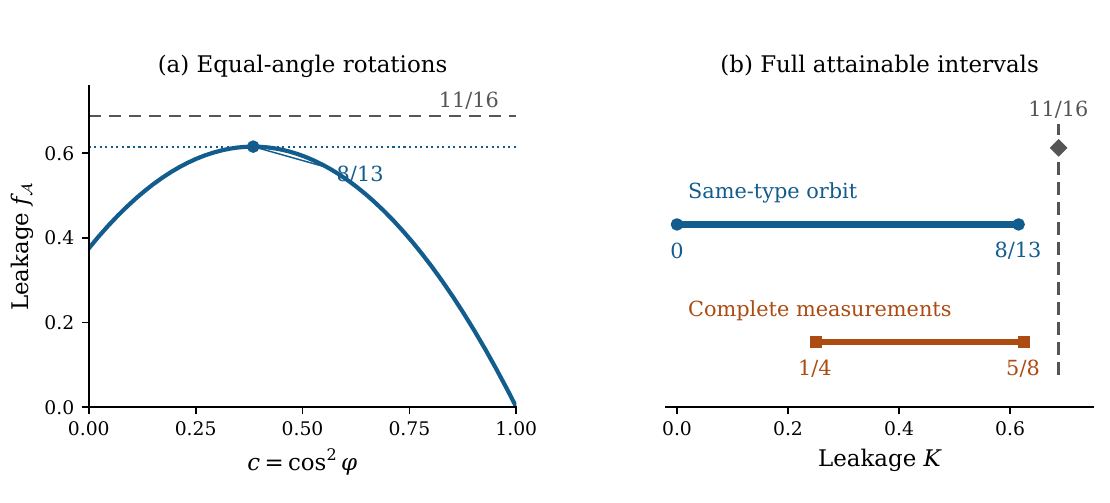}
\caption{Attainable leakage for $\A=\Mat(\mathbb C,2)\oplus\mathbb C I_2$.
(a) Along rotations with two equal principal angles, $c=\cos^2\varphi$,
the exact leakage is $f_{\A}=3/8+5c/4-13c^2/8$.
Its maximum $8/13$ occurs at $c=5/13$ and is the full orbit maximum,
strictly below the dimension bound $11/16$ (dashed line).
(b) The same-type orbit gives $[0,8/13]$, whereas complete rank-one
measurement algebras give $[1/4,5/8]$. The diamond marks the general
same-type dimension bound, which is not attained on this orbit.
The curves and endpoints are analytical results, not numerical estimates.}
\label{fig:ranges}
\end{figure}

Figure~\ref{fig:ranges} illustrates the distinction between the two
optimizations in the smallest full-block/scalar-block example. The orbit bound can fail even when the
algebra is free to explore its entire unitary orbit. The complete-measurement
range has different endpoints because the second algebra has a different
type.

\FloatBarrier

\section{Local response and intrinsic geometry}\label{sec:metric}
The attainable ranges describe finite separation. We now turn to small
displacements, where the response defines an intrinsic metric even when
the finite leakage is asymmetric. The cubic cancellation controls the
agreement between the two directions of comparison.

\subsection{The leakage directions and the cubic cancellation}
The conditional expectations form a commuting square:
$\PA\PAp=\PAp\PA=\PZ$, where
$\PZ(X)=\sum_J\Tr(\Pi_JX)\Pi_J/(n_Jd_J)$ is projection onto the center.
This follows by taking the two partial traces in Eq.~\eqref{eq:CE}.
Consequently
\begin{equation}\label{eq:Rproj}
 \PR=\id-\PA-\PAp+\PZ
\end{equation}
is the orthogonal projector onto $\Rsp=(\A+\Ap)^\perp$.
The center is added back because it belongs to both algebras and would
otherwise be subtracted twice. Equivalently,
$\PR=(\id-\PA)(\id-\PAp)$: the two commuting projections remove the
components internal to the algebra and to its commutant.

\begin{theorem}[Local expansion]\label{thm:shorttime}
For anti-Hermitian $X$ near zero,
\begin{equation}\label{eq:shorttime}
 f_{\A}(e^X)=\frac2d\norm{\PR X}_2^2+O(\norm{X}_2^4).
\end{equation}
The remainder is uniform for $X$ in a sufficiently small neighbourhood
of zero, with the algebra type fixed. For every fixed $X$, forward and backward leakage obey
\begin{equation}\label{eq:oddpartmain}
 f_{\A}(e^{tX})-f_{\A}(e^{-tX})=O(t^5).
\end{equation}
\end{theorem}

The quadratic coefficient is the Gaussian scrambling-rate expression of
Refs.~\onlinecite{OperationalMereology24} and~\onlinecite{mQPT}. The new cancellation removes the
cubic term for every type. Its mechanism is algebraic: a single commutator
cannot transfer a diagonal operator from one central block to another
diagonal block. The corresponding transition amplitude starts at order
$t^2$, its squared norm at order $t^4$, and the odd part therefore starts
no earlier than $t^5$ (Appendix~\ref{app:metric}). This is a local statement;
it does not establish symmetry at finite separation. Collinear types are
exactly even by Eq.~\eqref{eq:chordal}, as also follows from
Ref.~\onlinecite{ZanardiScrambling22}. The extension here is the cancellation
for non-collinear types. Exact asymmetry and sharpness of the fifth-order
bound are exhibited in Appendix~\ref{app:metric}.
The reversed unitary also has a direct geometric meaning. Joint unitary
invariance gives
$f_{\A}(e^{-tX})=K(e^{tX}\A e^{-tX},\A)$, so the two sides of
Eq.~\eqref{eq:oddpartmain} compare the same pair with opposite reference
algebras. Their agreement to fourth order improves the local contact
of both directed square roots, and of $\delta_K$, with the intrinsic
distance; the global metric property follows independently from
Theorem~\ref{thm:leakagemetric}.

\begin{corollary}[Global quadratic bound]\label{cor:globalquadratic}
For every anti-Hermitian $X$, with no smallness or horizontality
assumption,
\begin{equation}\label{eq:globalquadratic}
 f_{\A}(e^X)\le\frac2d\norm{\PR X}_2^2.
\end{equation}
Equivalently, for every time-independent Hermitian $H$ and every real $t$,
\begin{equation}\label{eq:globalquadraticH}
 K(\A,e^{-itH}\A e^{itH})
 \le\frac{2t^2}{d}\norm{\PR H}_2^2.
\end{equation}
The coefficient $2/d$ is optimal whenever the algebra orbit is nontrivial.
\end{corollary}
\begin{proof}
For an integer $m\ge1$, apply the directed triangle inequality to
the chain $\A_j=e^{jX/m}\A e^{-jX/m}$, $j=0,\ldots,m$.
Joint unitary invariance makes every adjacent leakage equal to
$f_{\A}(e^{X/m})$, so
\[
 \sqrt{f_{\A}(e^X)}\le m\sqrt{f_{\A}(e^{X/m})}.
\]
Theorem~\ref{thm:shorttime} gives
$m^2f_{\A}(e^{X/m})=(2/d)\norm{\PR X}_2^2+O(m^{-2})$.
Taking $m\to\infty$ proves Eq.~\eqref{eq:globalquadratic}, including
when $\PR X=0$. Substituting $X=-itH$ proves
Eq.~\eqref{eq:globalquadraticH}. For any $X$ with $\PR X\ne0$,
the local expansion along $sX$ as $s\to0$ shows that the coefficient
cannot be decreased.
\end{proof}
This inequality controls leakage at all times, while the Taylor
remainder in Theorem~\ref{thm:shorttime} remains a local statement.
Replacing $X$ by $-X$ gives the same bound for the reversed pair.

\subsection{The quotient metric}
Let $\uLie$ be the real Lie algebra of anti-Hermitian matrices.
The stabilizer of $\A$ under conjugation is its unitary normalizer
$\Nrm=\{V\in\Ud:V\A V^\dagger=\A\}$, so
$\AlgSet(\btau)=\Ud/\Nrm$. This is the finite-dimensional
trace-preserving instance of the unitary orbit of a conditional expectation~\cite{ArgeramiStojanoff}. Its Lie algebra and orthogonal complement are
\begin{equation}\label{eq:split}
 \nLie=(\A+\Ap)\cap\uLie,\qquad
 \mLie=\Rsp\cap\uLie,\qquad \uLie=\nLie\oplus\mLie.
\end{equation}
Indeed, if $[X,\A]\subseteq\A$, the bimodule property implies
$[(\id-\PA)X,\A]=0$, hence $X\in\A+\Ap$; the converse is immediate.
The elements of $\mLie$ are called horizontal generators: they represent
motions of the algebra after rotations that preserve it have been removed.

\begin{theorem}[Leakage metric]\label{thm:metric}
The quadratic form
\begin{equation}\label{eq:metric}
 g_{\A}(X)=\frac2d\norm{\PR X}_2^2
\end{equation}
has kernel exactly $\nLie$ and induces a smooth $\Ud$-invariant Riemannian
metric on $\AlgSet(\btau)$. It is the quotient of the bi-invariant metric
$Q(X,Y)=-(2/d)\Tr(XY)$ on $\Ud$, and thus is normal homogeneous. The orbit
dimension is $d^2-\dim\A-\dim\Ap+z$.
\end{theorem}

To see this, polarize Eq.~\eqref{eq:metric} over the real Lie algebra.
Its kernel is Eq.~\eqref{eq:split}; on $\mLie$ it equals $Q$.
Every normalizing unitary preserves $\A$, $\Ap$, and their orthogonal
complement, so the inner product descends smoothly and invariantly to the
quotient. The dimension follows by subtracting
$\dim\nLie=\dim\A+\dim\Ap-z$ from $d^2$.
The scalar and full algebras have one-point orbits; all other orbits carry
a positive-dimensional metric. Our normalization is
$f_{\A}(e^{tX})=t^2g_{\A}(X)+O(t^4)$: $g$ is one half of the Hessian.

For comparison, the defining projector distance of Ref.~\onlinecite{mQPT} is
$D(\A,\B)=d^{-1}\norm{\PA-\PB}_{\mathrm{HS}}$. Its infinitesimal
form is $g_{\rm proj}(X)=d^{-2}\norm{[\operatorname{ad}_X,\PA]}_{\mathrm{HS}}^2$,
where $\operatorname{ad}_X(Y)=[X,Y]$. Writing $X_{LJ}=\Pi_LX\Pi_J$ and
$Y=\PR X$, a block computation (Appendix~\ref{app:K}) gives, for every type,
\begin{equation}\label{eq:gproj}
 g_{\rm proj}(X)=\frac{2}{d^2}\Bigl[\sum_J\frac{2d_J}{n_J}\norm{Y_{JJ}}_2^2
 +\sum_{J\ne L}\Bigl(\frac{d_J}{n_J}+\frac{d_L}{n_L}\Bigr)\norm{X_{LJ}}_2^2\Bigr].
\end{equation}
Thus the projector metric weights the components of $\Rsp$ in
Eq.~\eqref{eq:Rblocks} below by the inverse central weights $d_J/n_J$, whereas
$g_{\A}$ weights them uniformly. For a collinear type all weights equal
$2d/\dim\Ap$, and Eq.~\eqref{eq:chordal} fixes the normalization:
\[
 g_{\A}=\frac{\dim\Ap}{2}\,g_{\rm proj},\qquad
 g_{\rm proj}(X)=\frac{4}{d\,\dim\Ap}\norm{\PR X}_2^2.
\]
Thus the earlier algebra susceptibility is, in this case, a constant
multiple of the pullback of our normal homogeneous metric. The two forms
are proportional exactly when all weights carried by nonzero components of
$\Rsp$ coincide. This also happens for
$\A=\Mat(\mathbb C,a)\oplus\mathbb CI_b$, where $\Rsp$ consists of the
off-diagonal blocks only and $g_{\A}=[(a+b)b/(ab+1)]\,g_{\rm proj}$; for a
generic type the ratio $g_{\A}/g_{\rm proj}$ depends on the direction $X$,
and the Haar weights in $W_{\A}$ are essential to obtaining
Eq.~\eqref{eq:metric}.

In Hermitian notation $X=-iH$, only the component of $H$ orthogonal to
both $\A$ and $\Ap$ contributes. Within a sector it couples the two tensor
factors; between sectors it changes the central-block decomposition.
More explicitly,
\begin{equation}\label{eq:Rblocks}
 \Rsp=\bigoplus_J\Mat_0(\mathbb C,n_J)\otimes\Mat_0(\mathbb C,d_J)
       \ \oplus\!\bigoplus_{J\ne L}\LL(\HH_L,\HH_J),
\end{equation}
where $\Mat_0$ denotes traceless matrices and $\LL(\HH_L,\HH_J)$ denotes
linear maps from sector $L$ to sector $J$.
For an ordinary tensor-factor subsystem $\A=I_n\otimes\Mat(\mathbb C,m)$,
write a Hermitian generator as
$H=\lambda I+H_1\otimes I_m+I_n\otimes H_2+H_{\rm int}$, with
$H_1,H_2$ traceless and both partial traces of $H_{\rm int}$ zero.
Then $\PR H=H_{\rm int}$. Thus the leading leakage is
$2t^2\norm{H_{\rm int}}_2^2/(nm)$: local rotations preserve the subsystem,
whereas the interaction component moves its observable algebra.
Equation~\eqref{eq:Rblocks} extends this familiar distinction to multiple
sectors, including motions that mix them.

\subsection{Geodesics and distance}
For global distance the full normalizer matters. Its identity component is
\begin{equation}\label{eq:N0}
 N(\A)_0=\left\{\bigoplus_J V_J\otimes R_J:
 V_J\in\mathrm U(n_J),\ R_J\in\mathrm U(d_J)\right\}.
\end{equation}
The other components permute sectors of equal type $(n_J,d_J)$.
To verify this, a normalizing unitary must permute the minimal central
projections while preserving their ranks and matrix-algebra dimensions.
After this permutation, its action in each sector is a matrix-algebra
automorphism, implemented by $R_J$; the remaining unitary commutes with
that algebra and is $V_J\otimes I$. This completes the list of components.

Let $\dist$ denote the infimum of the metric lengths of piecewise smooth
paths within $\AlgSet(\btau)$.
\begin{theorem}[Geodesics and intrinsic distance]\label{thm:dist}
The geodesics through $\A$ are exactly
\begin{equation}\label{eq:geodesics}
 \gamma_H(t)=e^{-itH}\A e^{itH},\qquad
 H=H^\dagger,\quad \PA(H)=\PAp(H)=0,
\end{equation}
of speed $\sqrt{2/d}\norm{H}_2$. The metric is complete. If
$\B=U_0\A U_0^\dagger$, its distance is
\begin{equation}\label{eq:mainformula}
 \dist(\A,\B)=\sqrt{\frac2d}\min_{V\in N(\A)}
       \left(\sum_{j=1}^d\vartheta_j(U_0V)^2\right)^{1/2},
\end{equation}
where $e^{i\vartheta_j(W)}$ are the eigenvalues of $W$, with
$\vartheta_j(W)\in(-\pi,\pi]$. Equivalently,
\begin{equation}\label{eq:distH}
 \dist(\A,\B)=\sqrt{\frac2d}\min\left\{\norm{H}_2:
 H=H^\dagger,\ \PA(H)=\PAp(H)=0,\ e^{-iH}\A e^{iH}=\B\right\}.
\end{equation}
Both minima are attained; the first is over the full normalizer, including all permutations of equal-type sectors.
\end{theorem}

These statements specialize the geometry of a quotient by a closed
subgroup of a compact group~\cite{ONeill66,CheegerEbin75}, see
Ref.~\onlinecite{Besse87}, Chaps.~7 and~9.
The orbit map preserves horizontal lengths; horizontal one-parameter
subgroups project to all geodesics. Minimizing the group distance to the
fiber $U_0N(\A)$ gives Eq.~\eqref{eq:mainformula}
(Appendix~\ref{app:geometry}). The normalizer removes internal rotations
and permutations of indistinguishable sectors. Equation~\eqref{eq:distH}
then says that every same-type pair can be connected by a horizontal
Hamiltonian, and distance is its least Hilbert--Schmidt cost.
Here the evolution time is one and $\hbar=1$; for a fixed duration
$T$, the corresponding integrated cost is $\sqrt{2/d}\,T\norm H_2$.
The minimization is over representations of an algebraic motion, rather
than over a prescribed set of laboratory controls. Indeed, $U_0$ and
$U_0V$ with $V\in N(\A)$ reach the same algebra; counting their full
unitary displacement without minimizing would assign a cost to rotations
that do not change the subsystem. A restricted Hamiltonian family can
explore less than the full orbit, as the example in Sec.~\ref{sec:ns}
will illustrate.

Along a minimizing geodesic approaching the diagonal, Theorem~\ref{thm:shorttime}
gives
\begin{equation}\label{eq:contact}
 \sqrt{K(\A,\B)}=\dist(\A,\B)+O(\dist(\A,\B)^3),\qquad
 \sqrt{K(\B,\A)}=\dist(\A,\B)+O(\dist(\A,\B)^3).
\end{equation}
Thus both directed square roots, and hence $\delta_K$, agree with the
intrinsic distance to leading order. The comparison also holds globally
for every fixed type.
\begin{corollary}[Leakage and intrinsic distance]\label{cor:globaldistance}
For all $\A,\B\in\AlgSet(\btau)$,
\begin{equation}\label{eq:globaldistance}
 \delta_K(\A,\B)\le\dist(\A,\B).
\end{equation}
\end{corollary}
The proof in Appendix~\ref{app:geometry} applies
Corollary~\ref{cor:globalquadratic} to a minimizing horizontal generator.
For collinear
types, this also follows from the isometric immersion
$\A\mapsto\sqrt{\rho/(2d)}\PA$: its ambient chord is $\delta_K$.
The commutant map is an isometry between the two dual orbits because
Eq.~\eqref{eq:Rproj} is unchanged by $\A\leftrightarrow\Ap$.

\section{Noiseless subsystems under local fields}\label{sec:ns}

We illustrate the local formalism using noiseless subsystems under
collective decoherence. Here leakage measures the motion of the whole
logical observable algebra, complementing state-fidelity studies~\cite{BaconLidarWhaley99}. For $N\ge2$ qubits with $d=2^N$, collective decoherence
couples the environment only through
$S_\alpha=\sum_{i=1}^N\sigma_\alpha^{(i)}$, $\alpha=x,y,z$, where
$\sigma_\alpha$ are Pauli matrices~\cite{ZanardiRasetti97,KnillLaflammeViola00,KempeBaconLidarWhaley01}.
Let $\A$ be the algebra generated by these collective spins. Schur--Weyl
duality~\cite{GoodmanWallach} gives
\begin{equation}\label{eq:nsdecomp}
 \HH=\bigoplus_J\mathbb C^{n_J}\otimes\mathbb C^{2J+1},\qquad
 \Ap=\bigoplus_J\Mat(\mathbb C,n_J)\otimes I_{2J+1}.
\end{equation}
Here $J$ ranges over total spins and $n_J$ is the spin multiplicity.
The commutant $\Ap$, spanned by qubit permutations, carries the noiseless
logical observables. These types are non-collinear for $N\ge2$; the central
weights in Eq.~\eqref{eq:cB} must therefore be retained.

For a perturbation $V=\sum_i\mathbf h_i\cdot\boldsymbol\sigma^{(i)}$,
with $\mathbf h_i\in\mathbb R^3$ and $\hbar=1$, put $U_t=e^{-itV}$.
The quantity $f_{\Ap}(U_t)$ measures how far the perturbed logical algebra
has moved from the commutant of the noise.
\begin{proposition}[Local-field response and global bound]\label{prop:ns}
For $N\ge2$, put $\bar{\mathbf h}=N^{-1}\sum_i\mathbf h_i$.
For all real $t$ and all fixed local fields,
\begin{equation}\label{eq:nsglobal}
 K(\Ap,U_t\Ap U_t^\dagger)
 \le2t^2\sum_i\norm{\mathbf h_i-\bar{\mathbf h}}^2.
\end{equation}
For each fixed $N$ and fixed fields, as $t\to0$,
\begin{equation}\label{eq:nslaw}
 K(\Ap,U_t\Ap U_t^\dagger)
 =2t^2\sum_i\norm{\mathbf h_i-\bar{\mathbf h}}^2+O(t^4).
\end{equation}
\end{proposition}

This evaluates the known quadratic scrambling rate~\cite{OperationalMereology24} on the collective-decoherence pair, with
the improved remainder supplied by Theorem~\ref{thm:shorttime}.
It gives an algebra-level version of the established perturbative
stability of noiseless encodings~\cite{BaconLidarWhaley99,KempeBaconLidarWhaley01}.
Equation~\eqref{eq:nsglobal} holds without a small-time restriction,
but no Taylor-remainder bound uniform in $N$ or field strength is asserted.
The proof separates the collective and relative field components.
Permutation unitaries belong to $\Ap$ and fix $\A$ pointwise. Their
conjugations commute with the orthogonal projection $\PA$, so projecting
an operator gives the same result as projecting its permutation average.
For a local Pauli operator that average is $S_\alpha/N\in\A$; hence
$\PA(\sigma_\alpha^{(i)})=S_\alpha/N$.
Likewise collective rotations belong to $\A$ and fix $\Ap$ pointwise.
Their average sends a local Pauli operator to zero, giving
$\PAp(\sigma_\alpha^{(i)})=0$. The commuting-square identity then gives
$\PZ(\sigma_\alpha^{(i)})=0$. Consequently
\[
 \PR V=V-\bar{\mathbf h}\cdot\mathbf S
       =\sum_i(\mathbf h_i-\bar{\mathbf h})\cdot\boldsymbol\sigma^{(i)}.
\]
The Pauli identity
$\Tr(\sigma_\alpha^{(i)}\sigma_\beta^{(j)})=2^N\delta_{ij}\delta_{\alpha\beta}$
makes the squared norm $2^N\sum_i\norm{\mathbf h_i-\bar{\mathbf h}}^2$.
Finally, $\PR$ is unchanged by exchanging $\A$ and $\Ap$, so
Corollary~\ref{cor:globalquadratic} and Theorem~\ref{thm:shorttime}
apply directly to the logical algebra and prove
Eqs.~\eqref{eq:nsglobal} and \eqref{eq:nslaw}, respectively.

The spatially uniform component lies in the noise algebra and contributes
no quadratic leakage. A purely collective field gives zero leakage at all
times. In combination with an inhomogeneous component, however, it can
affect higher-order terms when the two components do not commute.
The leading coefficient and the global upper bound depend only on
inhomogeneity; the exact finite-time leakage may still depend on the
collective field.

\subsection{Three qubits: restricted dynamics versus the full orbit}
For $N=3$, leakage is exactly even for any local field, not only the
single-qubit field below. To see this, write $U=u_1\otimes u_2\otimes u_3$
with $u_i\in\mathrm{SU}(2)$. Left multiplication by
$(u_1^\dagger)^{\otimes3}$ reduces it to $I\otimes v_2\otimes v_3$.
A common $\pi$ rotation about an axis perpendicular to the rotation axes
of $v_2,v_3$ conjugates both to their adjoints. Collective rotations
normalize the logical algebra, and $U^\dagger u_1^{\otimes3}
=I\otimes v_2^\dagger\otimes v_3^\dagger$. Invariance under left and
right normalizer multiplication proves $f_{\Ap}(U)=f_{\Ap}(U^\dagger)$.
This argument does not require a common field direction. In the
two-sector form of the symmetry criterion of Appendix~\ref{app:metric},
the statement reads $T_{12}(U)=T_{21}(U)$ for every product unitary.

For $N=3$, the noise and logical algebras have types
$\{(1,4),(2,2)\}$ and $\{(4,1),(2,2)\}$, respectively:
$\dim\A=20$, $\dim\Ap=5\le d$, so the counting
condition~\eqref{eq:counting} is satisfied, and the spin-$1/2$ sector
hosts one logical qubit.
For a unit field on one physical qubit,
$V=\mathbf n\cdot\boldsymbol\sigma^{(i)}$ with $\norm{\mathbf n}=1$,
the exact result is
\begin{equation}\label{eq:nsN3}
 f_{\Ap}(U_t)=\frac43\sin^2t-\frac89\sin^4t.
\end{equation}
Collective rotations and permutations make it independent of the chosen
axis and qubit. Its quadratic coefficient is $4/3$, agreeing with
Eq.~\eqref{eq:nslaw}, and its maximum is $1/2$ at $\sin^2t=3/4$.

The full orbit reaches $11/16$, the dimension bound. To see the distinction
constructively, write $\HH=\HH_{3/2}\oplus\HH_{1/2}$, identify both sectors
with $\mathbb C^4$, and retain the multiplicity--spin tensor product on
$\HH_{1/2}=\mathbb C^2\otimes\mathbb C^2$. If $\mathsf S$ swaps those two
factors, then
\begin{equation}\label{eq:nsU}
 U_\star=\frac1{\sqrt2}\begin{pmatrix}I_4&\mathsf S\\ I_4&-\mathsf S\end{pmatrix}
 \quad\text{satisfies}\quad\Ap\qo U_\star\Ap U_\star^\dagger.
\end{equation}
Consequently $f_{\Ap}(U_\star)=1-20/64=11/16$ by
Theorem~\ref{thm:bound}; the Haar average over the orbit is
$649/1008\approx0.644$. Appendix~\ref{app:ns} verifies both formulas.
The gap $1/2<11/16$ is a restriction of the single-qubit dynamics, whereas
the gap $8/13<11/16$ in Sec.~\ref{sec:extremes} is an obstruction imposed
by the algebra type itself.

\section{Discussion and conclusions}\label{sec:summary}
The general formalism relates the relative position of observable
algebras to attainable leakage, measurement access, and the geometry of
subsystem motion. The equality criteria identify the embeddings needed
to saturate dimension bounds, and the deficit controls approximate
quasi-orthogonality and relative privacy in the induced Hilbert--Schmidt
norm. The full-block/scalar-block family illustrates a structural
obstruction to saturation. For every algebra type, the
complete-measurement interval and its attaining bases quantify both
unavoidable and maximal access to observables outside the subsystem.
Its upper endpoint gives the smallest optimal guessing probability for
a complete equiprobable orthogonal encoding observed through the algebra.
For every such encoding, $1-K$ is the pretty-good measurement success
probability and bounds optimal guessing as in Eq.~\eqref{eq:guessbounds}.

The square root satisfies a directed triangle inequality, so its
symmetrization $\delta_K$ is a metric without collinearity or
common-type assumptions; qubit MASAs show that the exponent $1/2$ is
optimal. This extends the established collinear
and classical partition constructions while retaining the Haar weights.
On each fixed-type orbit it is bounded by the intrinsic distance.
Along every one-parameter unitary group, the quadratic response also
provides the global bound in Eq.~\eqref{eq:globalquadraticH}.
Locally, the same functional yields a normal homogeneous metric after
rotations preserving the algebra have been removed. Universal cubic
cancellation explains the agreement of forward and backward leakage
through fourth order; the fifth-order example shows the limit of this
local symmetry. The metric's Hamiltonian cost allows unrestricted
motion on the algebra orbit. It need not coincide with the cost or
reachable set of a prescribed laboratory control family.

The collective-decoherence examples illustrate the operational meaning
and scope of the general results. Collective rotation averaging realizes
the information-hiding problem, while local fields on noiseless
subsystems give both a quadratic leakage rate and an all-time upper
bound controlled by field inhomogeneity. The latter does not imply a
Taylor approximation uniform in the number of qubits or field strength.
These are statements about logical observable algebras. Turning them into a bound on
encoded-state fidelity, a noise-induced decay rate, or a recovery error
would require specifying states, noise dynamics, or a recovery procedure.
Likewise, the measurement interval compares outcome projectors with the
subsystem algebra; it does not specify the measurement instrument.

The main open problem is the orbit maximum for general type, including
which types admit the quasi-orthogonal embeddings in
Proposition~\ref{prop:extTau}. Another is the classification of types or
dynamics for which finite leakage is exactly even. Collinear types and
the full-block/scalar-block family have this property, while the exact
examples in Appendix~\ref{app:metric} rule it out in general.

\section*{Supplementary Material}
\textbf{Computational supplement} (\texttt{computational\_supplement.zip}).
Python code, recorded outputs and reproduction instructions for selected
algebra identities, local expansions, attaining constructions, three-qubit
calculations, state-discrimination certificates, four-qubit collective
averaging, leakage-metric inequalities, global quadratic bounds,
quantitative near-saturation, and the analytical figure.

\begin{acknowledgments}
\noindent\textbf{AI-use disclosure.}
During the preparation and revision of this manuscript, the authors used
Claude Fable 5.2 (Anthropic) and ChatGPT-6.2 Astra (OpenAI).
These tools were used repeatedly and in alternation, and their outputs
were cross-checked against one another, so that individual contributions
cannot be separated. Collectively they assisted with drafting and revising
prose, LaTeX preparation and formatting, derivations and clarification of
proofs, symbolic and numerical cross-checks, generation of numerical code,
preparation of the analytical figure, and critical examination of
successive drafts. Reproducible checks are supplied as supplementary
data. The authors reviewed, validated and critically assessed the
AI-assisted material and take full responsibility for the accuracy,
integrity and originality of the manuscript.
\end{acknowledgments}

\appendix
\section{Weighted representation and generator identities}\label{app:K}
Two different averages enter the representation. Conjugation by unitaries
of an algebra projects onto its commutant, while the second moment of a
Haar unitary regarded as a vector in Hilbert--Schmidt space produces the
weighted frame operator. The following identities keep these roles
separate.
For any algebra $\C$ with canonical generators $\{e_\alpha\}$ as in
Eq.~\eqref{eq:kbasis}, direct matrix-unit multiplication gives
\begin{equation}\label{eq:frame}
 \sum_\alpha e_\alpha^\dagger e_\alpha
 =\sum_\alpha e_\alpha e_\alpha^\dagger=\Id,\qquad
 \sum_\alpha e_\alpha X e_\alpha^\dagger=\mathbb P_{\C'}(X).
\end{equation}
The generator set is closed under adjoints. Expanding the squared
commutators and using self-adjointness of the conditional expectation gives
\begin{equation}\label{eq:commleakgen}
 \sum_\alpha\norm{[e_\alpha,Y]}_2^2
 =2\bigl(\norm{Y}_2^2-\langle Y,\mathbb P_{\C'}Y\rangle\bigr)
 =2\norm{(\id-\mathbb P_{\C'})Y}_2^2.
\end{equation}

For a Haar unitary $W$ in $\mathrm U(\B)$, independence of the block
unitaries and the matrix-element identity
$\mathbb E[W_{pq}\overline{W_{rs}}]=\delta_{pr}\delta_{qs}/d_L^{\B}$
within block $L$ imply
\begin{equation}\label{eq:covariance}
 \mathbb E_W|W\rangle\langle W|
 =\sum_\alpha|k_\alpha\rangle\langle k_\alpha|=W_{\B}.
\end{equation}
Here $|X\rangle\langle Y|$ denotes the super-operator
$Z\mapsto X\Tr(Y^\dagger Z)$. The orthogonal generators in block $L$
have squared norm $n_L^{\B}/d_L^{\B}$, so their frame operator is that
scalar times projection onto the block. This proves Eq.~\eqref{eq:cB}
and $\TrHS W_{\B}=\sum_Ln_L^{\B}d_L^{\B}=d$.
Cross terms between distinct blocks vanish because each block unitary
has zero Haar mean. Within a block, each matrix coefficient has variance
$1/d_L^{\B}$; the multiplicity factor contributes its Hilbert--Schmidt
norm $\sqrt{n_L^{\B}}$. This is the origin of the ratio
$n_L^{\B}/d_L^{\B}$ in the frame operator.

Haar averaging conjugation over $\mathrm U(\Ap)$ gives $\PA$.
For a fixed unitary $W$, expansion of the commutator therefore yields
$\mathbb E_V\norm{[V,W]}_2^2=2d-2\langle W,\PA W\rangle$.
Averaging over $W$ and using Eq.~\eqref{eq:covariance} proves
Eq.~\eqref{eq:Ktrace}. The total generator weight and
Eq.~\eqref{eq:commleakgen} prove Eq.~\eqref{eq:Kcomm}, including the
containment criterion. This derivation also establishes basis independence
without choosing preferred matrix units.

\begin{proof}[Proof of Theorem~\ref{thm:leakagemetric}]
Put $Q_{\C}=\id-\PC$, and similarly for other algebras. Let
$e_\gamma$ be the canonical generators of $\C$ and set
$f_\gamma=\PB(e_\gamma)$. This family lies in $\B$ and is closed
under adjoints. The Schwarz inequality for the unital completely
positive map $\PB$, together with Eq.~\eqref{eq:frame}, gives
\[
 S:=\sum_\gamma f_\gamma^\dagger f_\gamma
   =\sum_\gamma f_\gamma f_\gamma^\dagger\le\Id.
\]
The map $T(X)=\sum_\gamma f_\gamma Xf_\gamma^\dagger$ is also
positive as a Hilbert--Schmidt super-operator. This property requires
an argument beyond complete positivity. Choose any Kraus representation
$\PB(X)=\sum_i r_iXr_i^\dagger$. Equation~\eqref{eq:frame} gives
\begin{align}\label{eq:compressedpositive}
 \langle X,T(X)\rangle
 &=\sum_{i,j}\left\langle r_i^\dagger Xr_j,
       \mathbb P_{\C'}(r_i^\dagger Xr_j)\right\rangle\nonumber\\
 &=\sum_{i,j}\norm{\mathbb P_{\C'}(r_i^\dagger Xr_j)}_2^2\ge0.
\end{align}
Expanding the commutators, using closure under adjoints, yields
\[
 \sum_\gamma\norm{[X,f_\gamma]}_2^2
 =\Tr[X^\dagger(SX+XS-2T(X))]\le2\norm X_2^2.
\]
Since $f_\gamma\in\B$, replacing $X$ by $Q_{\Bp}X$ leaves every
commutator unchanged. Thus
\begin{equation}\label{eq:compressedcommutators}
 \sum_\gamma\norm{[X,f_\gamma]}_2^2
 \le2\norm{Q_{\Bp}X}_2^2.
\end{equation}
For any operator $Y$, Haar averaging over $V\in\mathrm U(\Ap)$
gives $\tfrac12\mathbb E_V\norm{[V,Y]}_2^2=\norm{Q_{\A}Y}_2^2$.
Averaging Eq.~\eqref{eq:compressedcommutators} therefore proves
\[
 \sum_\gamma\norm{Q_{\A}f_\gamma}_2^2
 \le\mathbb E_V\norm{Q_{\Bp}V}_2^2
 =dK(\Bp,\Ap)=dK(\A,\B),
\]
where the last equality is commutant duality. This is
Eq.~\eqref{eq:projectedgeneratorbound}. In the direct sum of the
generator Hilbert--Schmidt spaces, Minkowski's inequality now gives
\begin{align*}
 \sqrt{dK(\A,\C)}
 &\le\left(\sum_\gamma\norm{Q_{\A}Q_{\B}e_\gamma}_2^2\right)^{1/2}
   +\left(\sum_\gamma\norm{Q_{\A}\PB e_\gamma}_2^2\right)^{1/2}\\
 &\le\sqrt{dK(\B,\C)}+\sqrt{dK(\A,\B)}.
\end{align*}
Applying this inequality in both directions proves the triangle
inequality for $\delta_K$. Symmetry and nonnegativity are immediate,
and $\delta_K(\A,\B)=0$ is equivalent to both inclusions, hence to
$\A=\B$. Joint unitary invariance follows from Eq.~\eqref{eq:Kdef},
and commutant invariance from Eq.~\eqref{eq:dual}.
\end{proof}

\emph{Projector-displacement form.}
For Eq.~\eqref{eq:gproj}, note that $\operatorname{ad}_X$ is
anti-self-adjoint for $X\in\uLie$, so
$\norm{[\operatorname{ad}_X,\PA]}_{\mathrm{HS}}^2
=2\sum_u\norm{(\id-\PA)[X,u]}_2^2=2\sum_u\norm{[Y',u]}_2^2$,
the sum running over an orthonormal basis $\{u\}$ of $\A$, with
$Y'=(\id-\PA)X$ by the bimodule property. In sector $J$ the orthonormal
elements are $(d_J/n_J)^{1/2}e_{J,pq}$, and Eq.~\eqref{eq:frame} applied
blockwise gives
$\sum_{p,q}\norm{[Y',e_{J,pq}]}_2^2
=\norm{Y'\Pi_J}_2^2+\norm{\Pi_JY'}_2^2-2\norm{\PAp(\Pi_JY'\Pi_J)}_2^2$.
Decompose $Y'=\PR X+(\PAp-\PZ)X$. The second term is block diagonal and
lies in $\Ap$, so it cancels against the last term; the off-diagonal
blocks of $Y'$ are those of $X$; and $\norm{X_{LJ}}_2=\norm{X_{JL}}_2$
for anti-Hermitian $X$. Collecting terms with the weights $d_J/n_J$
gives Eq.~\eqref{eq:gproj}.

\section{Attaining the complete-measurement interval}\label{app:measurements}
The endpoint inequalities follow from reduced-state purity and sector
weights. Attainment requires a further step: one must realize all the
maximizing conditions in a single orthonormal basis, rather than in
individual vectors chosen independently. We prove the bounds first, then
construct such a basis, and finally establish that there are no gaps in
the interval.

\begin{proof}[Proof of Theorem~\ref{thm:masarange}]
\emph{The functional.} Let $\B$ be generated by the orthonormal basis
$\{\lvert i\rangle\}$, $P_i=\lvert i\rangle\!\langle i\rvert$, and write
$\lvert i_J\rangle:=\Pi_J\lvert i\rangle\in\HH_J\cong\mathbb C^{n_J}\otimes
\mathbb C^{d_J}$, $p_J^{(i)}:=\norm{i_J}^2$, and
$\sigma_J^{(i)}:=\Tr_{n_J}\bigl(\lvert i_J\rangle\!\langle i_J\rvert\bigr)$, a
positive operator on $\mathbb C^{d_J}$ with $\Tr\sigma_J^{(i)}=p_J^{(i)}$ and
$\rank\sigma_J^{(i)}\le r_J$ (its rank is the Schmidt rank of
$\lvert i_J\rangle$). By Eq.~\eqref{eq:CE},
$\PA(P_i)=\bigoplus_Jn_J^{-1}I_{n_J}\otimes\sigma_J^{(i)}$, so that, by
Eq.~\eqref{eq:masaforms},
\begin{equation}
   K(\A,\B)=1-\frac Sd,\qquad
   S:=\sum_i\norm{\PA(P_i)}_2^2=\sum_{i,J}\frac{\Tr[(\sigma_J^{(i)})^2]}{n_J}.
   \nonumber
\end{equation}

\emph{Two-sided bound.} For a positive operator $\sigma$ of trace $p$ and rank
at most $r$ one has $p^2/r\le\Tr\sigma^2\le p^2$, with equality on the right if
and only if $\rank\sigma\le1$ and on the left if and only if $\sigma$ has
exactly $r$ equal nonzero eigenvalues (or $p=0$). Moreover
$\sum_ip_J^{(i)}=\Tr\Pi_J=n_Jd_J$ and $0\le p_J^{(i)}\le1$, whence
$\sum_i(p_J^{(i)})^2\le n_Jd_J$, with equality if and only if every
$p_J^{(i)}\in\{0,1\}$, and, by the Cauchy--Schwarz inequality over the $d$
values of $i$, $\sum_i(p_J^{(i)})^2\ge(n_Jd_J)^2/d$, with equality if and only
if $p_J^{(i)}=n_Jd_J/d$ for all $i$. Combining,
\begin{equation}
   \frac1d\sum_J\frac{n_Jd_J^2}{r_J}\ \le\ S\ \le\ \sum_Jd_J ,\nonumber
\end{equation}
and $n_Jd_J^2/r_J=d_J\max\{n_J,d_J\}$, which gives $m_{\A}\le K(\A,\B)\le M_{\A}$.
Equality on the right holds if and only if every $p_J^{(i)}\in\{0,1\}$ and every
$\sigma_J^{(i)}$ has rank at most one, i.e., every $\lvert i\rangle$ lies in a
single sector and is a product vector there; equality on the left holds if and
only if every $p_J^{(i)}=n_Jd_J/d$ and every $\sigma_J^{(i)}$ has exactly $r_J$
equal nonzero eigenvalues, i.e., every component $\lvert i_J\rangle$ is
maximally entangled. These are the stated equality conditions.

\emph{Attainment: construction.} The product basis adapted to the sectors
attains the upper bound on $S$, hence the minimum leakage. To attain the
lower bound on $S$, we use a seed vector with the required sector weights
and maximally entangled components. Its amplitudes in a product basis
will all have the same modulus. A discrete phase orbit then produces an
orthonormal basis, while acting locally within each sector to preserve
its Schmidt coefficients.

In the following construction all indices are zero-based: order the product basis
$\lvert J;a,b\rangle$ ($a\in\{0,\dots,n_J-1\}$, $b\in\{0,\dots,d_J-1\}$) of $\HH$
by sectors, with $k_J:=\sum_{L<J}n_Ld_L$ the offset of sector $J$, and let
$\omega:=e^{2\pi i/d}$. Let $g\in\Ud$ be diagonal in this basis with
$g\lvert J;a,b\rangle=\omega^{k_J+ad_J+b}\lvert J;a,b\rangle$; as $(J,a,b)$ runs
over the basis the exponent $k_J+ad_J+b$ runs over $0,1,\dots,d-1$ exactly once,
so that the $d$ eigenvalues of $g$ are the $d$ distinct $d$-th roots of unity.
Let
\begin{equation}\label{eq:masamaxbasis}
   \lvert v\rangle:=\bigoplus_J\sqrt{\frac{n_Jd_J}{d}}\,\lvert\psi_J\rangle,\qquad
   \lvert i\rangle:=g^{\,i}\lvert v\rangle,\quad i\in\{0,\dots,d-1\},
\end{equation}
where, for $n_J\le d_J$, $\lvert\psi_J\rangle=n_J^{-1/2}\sum_{a=0}^{n_J-1}\lvert
a\rangle\otimes\lvert f_a\rangle$ with $\lvert f_a\rangle$ the first $n_J$ columns
of the Fourier matrix of $\mathbb C^{d_J}$ (for $n_J>d_J$ the roles of the two
factors are exchanged); each $\lvert\psi_J\rangle$ is maximally entangled and
unbiased with respect to the product basis. It remains to verify that these vectors form an orthonormal basis and
preserve the required sector data.

\emph{Verification of the construction.} The basis \eqref{eq:masamaxbasis} is
orthonormal because every component of $\lvert v\rangle$ in the eigenbasis of
$g$ has modulus $d^{-1/2}$ [$\lvert\langle J;a,b\vert v\rangle\rvert^2
=(n_Jd_J/d)\cdot(n_Jd_J)^{-1}$, as $\lvert\psi_J\rangle$ is unbiased with respect
to the product basis] and the exponents of $g$ form a complete residue system
modulo $d$, so that $\langle g^iv\vert g^{i'}v\rangle
=\tfrac1d\sum_{k=0}^{d-1}\omega^{k(i'-i)}=\delta_{ii'}$; the sector weights of
$g^i\lvert v\rangle$ are $n_Jd_J/d$, since $g$ is unitary and preserves the
sectors, and its sector components $(u_J\otimes w_J)^i\lvert\psi_J\rangle$, with
$u_J=\omega^{k_J}\operatorname{diag}(\omega^{ad_J})_{a=0}^{n_J-1}$ and
$w_J=\operatorname{diag}(\omega^b)_{b=0}^{d_J-1}$, are maximally entangled
because local unitaries preserve the Schmidt coefficients.

\emph{The interval.} The endpoint gap is
$d^{-2}\sum_J d_J[d-\max\{n_J,d_J\}]$. Every summand is nonnegative;
it vanishes for all $J$ only for a single sector with $\min\{n_J,d_J\}=1$.
The set of MASAs is the orbit of one of them under the
connected group $\Ud$, and $U\mapsto K(\A,U\B_0U^\dagger)$ is continuous (a
polynomial in the entries of $U$ and $\overline U$), so the set of values is a
compact interval, namely $[m_{\A},M_{\A}]$. Finally, the inequality
\eqref{eq:masamaxbound} and its equality cases follow from
$d_J\max\{n_J,d_J\}\ge n_Jd_J$ and $d_J\max\{n_J,d_J\}\ge d_J^2$, each with
equality if and only if the corresponding ordering holds in sector $J$.
\end{proof}

\section{Orbit attainment and the full-block maximum}\label{app:extremes}
\begin{proof}[Proof of Proposition~\ref{prop:extTau}]
Containment of two same-type algebras forces equality, so the only orbit
zero is $\A$. Suppose first that $\dim\Ap\ge\dim\A$. The binding bound
in Eq.~\eqref{eq:bound} is attained exactly when
$\A\qo U\A U^\dagger$. If $\dim\A\ge\dim\Ap$, duality identifies the
same value with $K(\Ap,U^\dagger\Ap U)$, whose binding bound is attained
exactly when $\Ap\qo U^\dagger\Ap U$. In a dimension tie both conditions
are equivalent by Eq.~\eqref{eq:boundeq}. Compactness of the unitary group
ensures that the maximum exists.

If $\A=\bigoplus_J\mathbb C\Pi_J$ is abelian, put
$s_J=\rank\Pi_J$ and choose an orthonormal basis adapted to the sectors.
Let $U$ take this basis to its Fourier basis and $Q_J=U\Pi_JU^\dagger$.
Then $\Tr(\Pi_JQ_L)=s_Js_L/d$, so the traceless parts of the $\Pi_J$ and
$Q_L$ are orthogonal. Since $\dim\A\le\dim\Ap$, this attains the bound.
If $\Ap$ is abelian, apply the same construction to it and use duality.
\end{proof}

\begin{proof}[Proof of Proposition~\ref{prop:eightthirteen}]
We first express the retained weight through two subspace overlaps. We
then fix their first moment and minimize their second moment. The
remaining optimization is one-dimensional, and the minimizing angles can
be realized by independent rotations in mutually orthogonal planes.

\emph{Retained weight.}
Write $\Pi_1=\Pi$, $\Pi_2=\Id-\Pi$, $Q_J=U\Pi_JU^\dagger$ and
$x=\Tr(\Pi_1Q_1)$, $y=\Tr[(\Pi_1Q_1)^2]$. We first compute on the
commutant $\Ap=\mathbb C\Pi_1\oplus\Mat(\ran\Pi_2)$, whose canonical
generators are $\Pi_1$ and $b^{-1/2}|p\rangle\langle q|$ in $\ran\Pi_2$.
Its conditional expectation is
$\PAp(Y)=a^{-1}\Tr(\Pi_1Y)\Pi_1+\Pi_2Y\Pi_2$. If $\{q_p\}$ is an
orthonormal basis of $\ran Q_2$, the retained weight is
\[
 S=\norm{\PAp(Q_1)}_2^2+
 b^{-1}\sum_{p,q}\norm{\PAp(|q_p\rangle\langle q_q|)}_2^2
 =\frac{x^2}{a}+\left(1+\frac1{ab}\right)(a-2x+y)
                  +\frac{(b-a+x)^2}{b}.
\]
Here $\Tr[(\Pi_2Q_1)^2]=\Tr[(Q_2\Pi_1)^2]=a-2x+y$ and
$\Tr(\Pi_2Q_2)=b-a+x$. Therefore $f_{\Ap}(U)=1-S/d$.
The principal angles between a subspace and its image under $U$ are the
same for $U^\dagger$ (the compressed matrices are adjoints), so $x,y$ are
unchanged by $U\mapsto U^\dagger$. Duality then gives
\begin{equation}\label{eq:G1221}
 f_{\A}(U)=f_{\Ap}(U^\dagger)=1-\frac1d
 \left[\frac{x^2}{a}+\left(1+\frac1{ab}\right)(a-2x+y)
                  +\frac{(b-a+x)^2}{b}\right].
\end{equation}

Exchanging $\A$ and $\Ap$ exchanges $a,b$. The nonzero principal angles
of two subspaces agree with those of their orthogonal complements, and
inversion of $U$ preserves them. When $a>b$,
$\dim(\ran\Pi\cap U\ran\Pi)\ge2a-d=a-b$, forcing that many
zero angles. It therefore suffices to take $a\le b$.

\emph{Optimizing the angles.}
The $a$ values $c_k=\cos^2\varphi_k$ can then be chosen independently
in $[0,1]$. Indeed, pair an orthonormal basis $p_k$ of $\ran\Pi_1$ with
$a$ orthonormal vectors $r_k$ in $\ran\Pi_2$, possible because $b\ge a$.
The vectors $q_k=\sqrt{c_k}p_k+\sqrt{1-c_k}r_k$ are orthonormal and
span an admissible rotated full-block subspace with those angles; the
plane rotations extend to a unitary on $\HH$.
Now $x=\sum_kc_k$ and $y=\sum_kc_k^2$.
At fixed $x$, Cauchy--Schwarz gives $y\ge x^2/a$, with equality exactly
when all $c_k=x/a$. The positive coefficient of $y$ in $S$ therefore
forces equal angles at a maximizer. Substitution gives the quadratic
\[
 s(x)=\frac{a^2+2ab+1}{a^2b}x^2
       -\frac{2(1+a^2)}{ab}x+\frac{a^2+b^2-ab+1}{b},\qquad 0\le x\le a.
\]
Its unique minimum is at $x_*=a(1+a^2)/(a^2+2ab+1)\in(0,a)$.
Thus $1-s(x_*)/(a+b)=4a^2b/[(a+b)(a^2+2ab+1)]$, with the equality
condition in Eq.~\eqref{eq:anglesmax}. Restoring $m,M$ proves the result.
Subtracting this value from $1-(M^2+1)/(m+M)^2$ yields Eq.~\eqref{eq:gap}.
\end{proof}

\section{Proof of the local expansion}\label{app:metric}
The argument has two parts. The generator identities reduce the quadratic
coefficient to the single projector $\PR$. To exclude a cubic term, we
then examine only the difference between forward and backward leakage;
the weighted block overlaps make that difference especially simple.

\emph{Quadratic response.}
Let $\{e_\beta\}$ and $\{f_\gamma\}$ be the canonical generators of $\A$
and $\Ap$. Applying Eq.~\eqref{eq:Kcomm} to $U\A U^\dagger$ and expanding
$U=e^X$ gives the following expression. Since
$[f_\gamma,e_\beta]=0$, each commutator starts at first order in $X$,
and its squared norm starts at second order:
\[
 f_{\A}(e^X)=\frac1{2d}\sum_{\gamma,\beta}
 \norm{[f_\gamma,[X,e_\beta]]}_2^2+O(\norm{X}_2^3)
 =\frac1d\sum_\beta\norm{(\id-\PA)[X,e_\beta]}_2^2+O(\norm{X}_2^3).
\]
The bimodule property gives the identity
$(\id-\PA)[X,e_\beta]=[(\id-\PA)X,e_\beta]$.
Using Eq.~\eqref{eq:commleakgen} again, the sum is
\[
 \sum_\beta\norm{[(\id-\PA)X,e_\beta]}_2^2
 =2\norm{(\id-\PAp)(\id-\PA)X}_2^2=2\norm{\PR X}_2^2.
\]
This proves the quadratic coefficient and the vanishing linear term.

\emph{Odd part and cubic cancellation.}
Let $P_J$ be the orthogonal super-operator
projection onto $\Pi_J\A\Pi_J$. Thus $\PA=\sum_JP_J$ and
$W_{\A}=\sum_J\omega_JP_J$, where $\omega_J=n_J/d_J$. If
$\mathcal U(Y)=UYU^\dagger$, put
\begin{equation}\label{eq:TLJ}
 T_{LJ}(U)=\TrHS(P_L\mathcal U P_J\mathcal U^\dagger)
         =\norm{P_L\mathcal U P_J}_{\mathrm{HS}}^2.
\end{equation}
Covariance of $W$ and Eq.~\eqref{eq:Ktrace} give, for $\B=U\A U^\dagger$,
\begin{equation}\label{eq:asym}
 K(\A,\B)=1-\frac1d\sum_{J,L}\omega_JT_{LJ}(U),\qquad
 K(\A,\B)-K(\B,\A)=\frac1d\sum_{J,L}(\omega_L-\omega_J)T_{LJ}(U).
\end{equation}
In the second identity one uses cyclicity of the super-operator trace
and exchanges $J,L$. The terms with $J=L$ cancel, leaving only transfers
between distinct central blocks. This cancellation is what makes it
unnecessary to expand every term of $K$ to third order separately.

Fix $X\in\uLie$ and let $D(Y)=[X,Y]$, so $\mathcal U_t=e^{tD}$.
For $J\ne L$, both $P_LP_J$ and $P_LDP_J$ vanish: if
$Y=\Pi_JY\Pi_J$, then
\[
 \Pi_L[X,Y]\Pi_L
 =\Pi_LX\Pi_JY\Pi_J\Pi_L-\Pi_L\Pi_JY\Pi_JX\Pi_L=0.
\]
One commutator can create off-diagonal blocks, but cannot yet create a
diagonal block in a different sector.
Thus $P_L\mathcal U_tP_J=O(t^2)$ and $T_{LJ}(U_t)=O(t^4)$.
Unitary invariance identifies $K(\B_t,\A)$ with $f_{\A}(e^{-tX})$.
Equation~\eqref{eq:asym} therefore makes the odd part of
$f_{\A}(e^{tX})$ of order $O(t^4)$. Analyticity and oddness improve this to
$O(t^5)$. The cubic homogeneous Taylor polynomial vanishes on every
direction $X$, hence identically. This proves Theorem~\ref{thm:shorttime}
with its multivariable $O(\norm{X}_2^4)$ remainder.

\emph{Exact asymmetry and sharpness.}
Take $\A=\mathbb C\Pi_1\oplus\mathbb C\Pi_2\oplus\mathbb C\Pi_3$
on coordinate sectors $\{1\},\{2,3\},\{4,5,6\}$ of ranks $s=(1,2,3)$.
Writing $t_{LJ}=\Tr(\Pi_LU\Pi_JU^\dagger)$, the generator formula gives
$f_{\A}(U)=1-\tfrac16\sum_{L,J}t_{LJ}^2/s_L$.
For $U(e_1,e_2,e_3,e_4,e_5,e_6)=(e_2,e_4,e_5,e_1,e_3,e_6)$,
\[
 (t_{LJ})=\begin{pmatrix}0&0&1\\1&0&1\\0&2&1\end{pmatrix},\qquad
 f_{\A}(U)=\frac7{18},\quad f_{\A}(U^\dagger)=\frac13.
\]
For the same algebra, let $X$ vanish outside
$\operatorname{span}\{e_1,e_2,e_4\}$ and have matrix
\[
 X_0=\begin{pmatrix}0&1&2\\-1&0&3\\-2&-3&0\end{pmatrix}
\]
in that ordered basis. For $L\ne J$,
$t_{LJ}(e^{tX})=(X_0)_{LJ}^2t^2+
(X_0)_{LJ}(X_0^2)_{LJ}t^3+O(t^4)$; diagonal overlaps are even.
The fifth coefficient of $f_{\A}(e^{tX})$ is therefore
$-\tfrac13\sum_{L\ne J}(X_0)_{LJ}^3(X_0^2)_{LJ}/s_L=-4/3$, so
\[
 f_{\A}(e^{tX})-f_{\A}(e^{-tX})=-\frac83t^5+O(t^7).
\]
This proves sharpness of Eq.~\eqref{eq:oddpartmain}.
More generally, Eq.~\eqref{eq:asym} is an exact symmetry criterion:
$\sum_{J<L}(\omega_L-\omega_J)(T_{LJ}-T_{JL})=0$.
It allows cancellation between unequal-weight sectors and does not
require each transfer to be symmetric separately. For a type with two
sectors of different weight it reduces to the single condition
$T_{12}(U)=T_{21}(U)$; this is the form in which the three-qubit
evenness of Sec.~\ref{sec:ns} appears.

\section{Quotient geodesics and distance}\label{app:geometry}
The orbit map $\pi:\Ud\to\AlgSet(\btau)$ is the quotient by the closed
subgroup $N(\A)$. With the metric $Q$ of Theorem~\ref{thm:metric}, its
vertical space at the identity is $\nLie$, its horizontal space is
$\mLie$, and $d\pi$ is an isometry on horizontal vectors. Left translates
give these spaces at every point. Thus $\pi$ is a Riemannian submersion~\cite{ONeill66,Besse87}.

For the bi-invariant group metric, the Koszul formula gives
$\nabla_XY=\tfrac12[X,Y]$ for left-invariant fields, hence
$e^{tX}$ is a group geodesic. For $X\in\mLie$ its body velocity is
horizontal at every time. The Riemannian-submersion connection identity~\cite{ONeill66} therefore makes its projection a geodesic. Conversely, every initial tangent
vector of the orbit has a unique horizontal representative, so uniqueness
of geodesics gives all curves in Eq.~\eqref{eq:geodesics}. The quotient is
compact and connected, hence complete, and every pair is joined by a
minimizing geodesic.

The distance formula follows from two inequalities. Let $\dU$ be the
group distance. Any group path from $\Id$ to $U_0V$, $V\in N(\A)$,
projects to a path from $\A$ to $\B$. Projection removes the vertical
velocity and cannot increase length, so
$\dist(\A,\B)\le\inf_V\dU(\Id,U_0V)$.
Conversely, horizontally lift any orbit path starting at $\A$, choosing
the initial lift $\Id$. A lift exists for the connection defined by the
horizontal spaces, preserves length, and ends at some point of
$U_0N(\A)$. Its length is at least the group distance to that endpoint.
Taking the infimum over orbit paths proves the reverse inequality, hence
\[
 \dist(\A,\B)=\min_{V\in N(\A)}\dU(\Id,U_0V).
\]
Compactness of the fiber ensures attainment. For the bi-invariant metric,
every minimizing group geodesic is an exponential, and the least-norm
anti-Hermitian logarithm of $W$ has eigenvalues $i\vartheta_j(W)$ with
$\vartheta_j\in(-\pi,\pi]$. Its length is
$\sqrt{2/d}(\sum_j\vartheta_j^2)^{1/2}$. This proves
Eq.~\eqref{eq:mainformula}, including eigenvalue $-1$, where either choice
of phase sign has the same norm. A minimizing orbit geodesic has a
horizontal initial generator, proving existence and equality in
Eq.~\eqref{eq:distH}; any other such generator yields a path of the stated
length and cannot have smaller norm.

For Eq.~\eqref{eq:contact}, take a minimizing horizontal generator $X$:
$\dist(\A,\B)=\sqrt{2/d}\norm{X}_2$. The local expansion reads
$K(\A,\B)=\dist(\A,\B)^2+O(\dist(\A,\B)^4)$, and the reversed pair
has the same expansion. Taking square roots proves the claim.

\begin{proof}[Proof of Corollary~\ref{cor:globaldistance}]
Choose a minimizing horizontal $X$ with $\B=e^X\A e^{-X}$.
Then $\PR X=X$ and $\dist(\A,\B)=\sqrt{2/d}\norm X_2$.
Corollary~\ref{cor:globalquadratic}, applied to $X$ and $-X$, bounds
both directed leakages by $(2/d)\norm X_2^2$; joint unitary invariance
identifies $f_{\A}(e^{-X})$ with $K(\B,\A)$. Taking square roots
and their maximum proves Eq.~\eqref{eq:globaldistance}.
\end{proof}

On a collinear orbit Eq.~\eqref{eq:chordal} embeds the orbit in the
Hilbert--Schmidt space by $\A\mapsto\sqrt{\rho/(2d)}\PA$; comparison of
quadratic coefficients makes this an isometric immersion. Its chord is
no longer than any curve joining the two images, giving the same bound.

\section{The three-qubit calculation}\label{app:ns}
\subsection{A field on one qubit}
We compute the weight retained by the five canonical logical generators.
Only the spin-$1/2$ multiplicity state $a$ couples to the symmetric sector;
the state $b$ contains a singlet on qubits 2 and 3 and acquires only a
phase for a field along $z$ on qubit 1. This reduces the calculation to diagonal
populations and one multiplicity coherence.
By collective rotational and permutation covariance it suffices to take
$\Sigma=\sigma_z^{(1)}$. Write
$\HH=\HH_{3/2}\oplus(\mathbb C^2_{\rm mult}\otimes\mathbb C^2_{\rm spin})$.
In the multiplicity basis $a,b$, the highest-weight spin-$1/2$ states are
\[
 |b,+\rangle=(|\uparrow\uparrow\downarrow\rangle-|\uparrow\downarrow\uparrow\rangle)/\sqrt2,
 \qquad
 |a,+\rangle=(|\uparrow\uparrow\downarrow\rangle+|\uparrow\downarrow\uparrow\rangle
 -2|\downarrow\uparrow\uparrow\rangle)/\sqrt6.
\]
Together with the symmetric spin-$3/2$ states and the lowered partners,
these form an orthonormal coupled basis. For $c=\cos t$, $s=\sin t$ and
$U_t=cI-is\Sigma$,
\begin{align}\label{eq:nsUaction}
 U_t|b,\pm\rangle&=e^{\mp it}|b,\pm\rangle,\nonumber\\
 U_t|a,\pm\rangle&=(c\pm is/3)|a,\pm\rangle
                  +\beta_\pm|3/2,\pm1/2\rangle,\qquad
                  |\beta_\pm|^2=8s^2/9.
\end{align}
On the paired states $|3/2,\pm1/2\rangle$ the diagonal coefficient is
$c\mp is/3$ and the off-diagonal coefficient has the same magnitude;
$|3/2,\pm3/2\rangle$ acquire phases $e^{\mp it}$.
Only these magnitudes and the diagonal coefficients enter the calculation.

The conditional expectation onto the logical algebra obeys
\begin{equation}\label{eq:nsPnorm}
 \norm{\PAp(Y)}_2^2=\frac14|\Tr(\Pi_{3/2}Y)|^2+
 \frac12\norm{\Tr_{\rm spin}(\Pi_{1/2}Y\Pi_{1/2})}_2^2.
\end{equation}
Apply this to the evolved canonical generators
$\Pi_{3/2}$ and $2^{-1/2}|l\rangle\langle m|\otimes I_2$,
$l,m\in\{a,b\}$. Their retained squared norms are, respectively,
\[
 4-\frac{32}{9}s^2+\frac{64}{27}s^4,\qquad
 \begin{cases}
 1-\frac{16}{9}s^2+\frac{32}{27}s^4,&l=m=a,\\
 1,&l=m=b,\\
 (1-\frac43s^2)^2,&(l,m)=(a,b),(b,a).
 \end{cases}
\]
For example, the off-diagonal generators give the spin trace
$2\operatorname{Re}[e^{it}(c+is/3)]|a\rangle\langle b|
=2(1-4s^2/3)|a\rangle\langle b|$, before their normalization.
The first entry can be checked independently from the transferred
population. With $Q=U_t\Pi_{3/2}U_t^\dagger$ and $q=8s^2/9$, the two
coupled spin states each transfer weight $q$, so
\[
 \Tr(\Pi_{3/2}Q)=4-2q,\qquad
 \Tr_{\rm spin}(\Pi_{1/2}Q\Pi_{1/2})=2q|a\rangle\langle a|.
\]
Equation~\eqref{eq:nsPnorm} gives $(4-2q)^2/4+(2q)^2/2$, the stated
retained weight. For the normalized $a$-diagonal generator the analogous
quantity is $\tfrac12[(2q)^2/4+\{2(1-q)\}^2/2]$; the $b$-diagonal
generator is fixed and has squared norm one. These account for all five
generators, including the two adjoint off-diagonal ones.
Summing gives $S=8-32s^2/3+64s^4/9$; Eq.~\eqref{eq:Kcomm}, or
Eq.~\eqref{eq:Ktrace}, gives $K=1-S/8$ and proves Eq.~\eqref{eq:nsN3}.

\subsection{Attainment on the full orbit}
In Eq.~\eqref{eq:nsU}, $U_\star$ is unitary since $\mathsf S$ is unitary.
Let $\Pi_1=\Pi_{3/2}$, $\Pi_2=\Pi_{1/2}$. The rotated logical algebra
is spanned by
\[
 Q=\frac12\begin{pmatrix}I&I\\I&I\end{pmatrix},\qquad
 b_x=\frac12\begin{pmatrix}I_2\otimes x'&-I_2\otimes x'\\
                         -I_2\otimes x'&I_2\otimes x'\end{pmatrix},
 \quad x'\in\Mat(\mathbb C,2),
\]
obtained by conjugating $\Pi_1$ and $0\oplus(x'\otimes I_2)$.
The conditional expectation is
$\PAp(Y)=\Tr(\Pi_1Y)\Pi_1/4\oplus
[\Tr_{\rm spin}(\Pi_2Y\Pi_2)\otimes I_2]/2$.
Thus $\PAp(Q)=I/2=\Tr(Q)I/8$ and
$\PAp(b_x)=\Tr(x')I/4=\Tr(b_x)I/8$.
By linearity the algebras are quasi-orthogonal, proving
Eq.~\eqref{eq:nsU} and attainment of $11/16$.



\begin{thebibliography}{99}

\bibitem{Zanardi01} P. Zanardi,
``Virtual quantum subsystems,'' Phys. Rev. Lett. \textbf{87}, 077901 (2001).

\bibitem{ZanardiLidarLloyd04} P. Zanardi, D. A. Lidar, and S. Lloyd,
``Quantum tensor product structures are observable induced,''
Phys. Rev. Lett. \textbf{92}, 060402 (2004).

\bibitem{ZanardiRasetti97} P. Zanardi and M. Rasetti,
``Noiseless quantum codes,'' Phys. Rev. Lett. \textbf{79}, 3306 (1997).

\bibitem{KnillLaflammeViola00} E. Knill, R. Laflamme, and L. Viola,
``Theory of quantum error correction for general noise,''
Phys. Rev. Lett. \textbf{84}, 2525 (2000).

\bibitem{KribsLaflammePoulin05} D. Kribs, R. Laflamme, and D. Poulin,
``Unified and generalized approach to quantum error correction,''
Phys. Rev. Lett. \textbf{94}, 180501 (2005).

\bibitem{BenyKempfKribs07} C. B\'eny, A. Kempf, and D. W. Kribs,
\href{https://doi.org/10.1103/PhysRevLett.98.100502}{``Generalization of quantum error correction via the Heisenberg picture,''}
Phys. Rev. Lett. \textbf{98}, 100502 (2007).

\bibitem{LarkinOvchinnikov69} A. I. Larkin and Yu. N. Ovchinnikov,
``Quasiclassical method in the theory of superconductivity,''
Sov. Phys. JETP \textbf{28}, 1200 (1969).

\bibitem{HosurQiRobertsYoshida16} P. Hosur, X.-L. Qi, D. A. Roberts, and
B. Yoshida, ``Chaos in quantum channels,''
J. High Energy Phys. \textbf{02} (2016) 004.

\bibitem{MSS16} J. Maldacena, S. H. Shenker, and D. Stanford,
``A bound on chaos,'' J. High Energy Phys. \textbf{08} (2016) 106.

\bibitem{Swingle18} B. Swingle,
``Unscrambling the physics of out-of-time-order correlators,''
Nat. Phys. \textbf{14}, 988 (2018).

\bibitem{AndreadakisAnandZanardi23} F. Andreadakis, N. Anand, and P. Zanardi,
``Scrambling of algebras in open quantum systems,''
Phys. Rev. A \textbf{107}, 042217 (2023).

\bibitem{MAN} P. Zanardi,
\href{https://doi.org/10.1063/5.0196994}{``Mutual averaged non-commutativity of quantum operator algebras,''}
J. Math. Phys. \textbf{65}, 062202 (2024).

\bibitem{TomeSubspace10} A. M. Tom\'e, A. R. Teixeira, N. Figueiredo,
I. M. Santos, P. Georgieva, and E. W. Lang,
\href{https://doi.org/10.4310/SII.2010.v3.n3.a8}{``SSA of biomedical signals: A linear invariant systems approach,''}
Stat. Interface \textbf{3}, 345--355 (2010).

\bibitem{BengtssonMUB07} I. Bengtsson,
\href{https://doi.org/10.1063/1.2713445}{``Three ways to look at mutually unbiased bases,''}
AIP Conf. Proc. \textbf{889}, 40--51 (2007).

\bibitem{ZanardiCamposVenuti18} P. Zanardi and L. Campos Venuti,
``Quantum coherence generating power, maximally abelian subalgebras, and
Grassmannian geometry,'' J. Math. Phys. \textbf{59}, 012203 (2018).

\bibitem{SimoviciJaroszewicz03} D. A. Simovici and S. Jaroszewicz,
\href{https://home.ipipan.waw.pl/sj/pdf/egc03.pdf}{``Generalized conditional entropy and decision trees,''}
Rev. Intell. Artif. \textbf{17}(1--3), 369--380 (2003).

\bibitem{Christensen79} E. Christensen,
\href{https://doi.org/10.1007/BF01420203}{``Subalgebras of a finite algebra,''}
Math. Ann. \textbf{243}, 17--29 (1979).

\bibitem{PopaSinclairSmith04} S. Popa, A. M. Sinclair, and R. R. Smith,
\href{https://people.tamu.edu/~rrsmith/papers/corrected_perturbations.pdf}{``Perturbations of subalgebras of type $\mathrm{II}_1$ factors,''}
J. Funct. Anal. \textbf{213}, 346--379 (2004).

\bibitem{ZanardiScrambling22} P. Zanardi,
``Quantum scrambling of observable algebras,'' Quantum \textbf{6}, 666 (2022).

\bibitem{OperationalMereology24} P. Zanardi, E. Dallas,
F. Andreadakis, and S. Lloyd,
\href{https://doi.org/10.22331/q-2024-07-11-1406}{``Operational quantum mereology and minimal scrambling,''}
Quantum \textbf{8}, 1406 (2024).

\bibitem{mQPT} P. Zanardi, E. Dallas, and F. Andreadakis,
``Mereological quantum phase transitions,''
Phys. Rev. A \textbf{113}, 042201 (2026).

\bibitem{OhnoPetz09} H. Ohno and D. Petz,
\href{https://doi.org/10.1007/s10474-009-8171-5}{``Generalizations of Pauli channels,''}
Acta Math. Hung. \textbf{124}, 165 (2009).

\bibitem{Weiner10} M. Weiner,
``On orthogonal systems of matrix algebras,''
Linear Algebra Appl. \textbf{433}, 520 (2010).

\bibitem{ArgeramiStojanoff} M. Argerami and D. Stojanoff,
\href{https://doi.org/10.1215/ijm/1258138266}{``Orbits of conditional expectations,''}
Illinois J. Math. \textbf{45}, 243--263 (2001).

\bibitem{TPSgeometry} F. Andreadakis and P. Zanardi,
\href{https://doi.org/10.22331/q-2025-03-25-1668}{``Tensor product structure geometry under unitary channels,''}
Quantum \textbf{9}, 1668 (2025).

\bibitem{ZanardiLewis26} P. Zanardi and J. K. Lewis,
``Quantum scrambling of algebras of observables: the $\mathbb Z_2$-symmetric case,''
\href{https://arxiv.org/abs/2606.29137}{arXiv:2606.29137} (2026).

\bibitem{ChurchTrace11} A. Church, D. W. Kribs, R. Pereira, and S. Plosker,
\href{https://www.rintonpress.com/xxqic11/qic-11-910/0774-0783.pdf}{``Private quantum channels, conditional expectations, and trace vectors,''}
Quantum Inf. Comput. \textbf{11}, 774 (2011).

\bibitem{BartlettRudolphSpekkens04} S. D. Bartlett, T. Rudolph, and R. W. Spekkens,
\href{https://doi.org/10.1103/PhysRevA.70.032307}{``Decoherence-full subsystems and the cryptographic power of a private shared reference frame,''}
Phys. Rev. A \textbf{70}, 032307 (2004).

\bibitem{KorzekwaEncoding22} K. Korzekwa, Z. Pucha\l a, M. Tomamichel,
and K. \.Zyczkowski,
\href{https://doi.org/10.1109/TIT.2022.3157440}{``Encoding classical information into quantum resources,''}
IEEE Trans. Inf. Theory \textbf{68}, 4518--4530 (2022).

\bibitem{Takesaki} M. Takesaki,
\emph{Theory of Operator Algebras I} (Springer, New York, 1979).

\bibitem{Umegaki54} H. Umegaki,
``Conditional expectation in an operator algebra, I,''
Tohoku Math. J. \textbf{6}, 177 (1954).

\bibitem{SimoviciJaroszewicz02} D. A. Simovici and S. Jaroszewicz,
\href{https://doi.org/10.1109/TIT.2002.1013159}{``An axiomatization of partition entropy,''}
IEEE Trans. Inf. Theory \textbf{48}, 2138--2142 (2002).

\bibitem{Popa83} S. Popa,
``Orthogonal pairs of $*$-subalgebras in finite von Neumann algebras,''
J. Operator Theory \textbf{9}, 253 (1983).

\bibitem{Petz07} D. Petz,
``Complementarity in quantum systems,''
Rep. Math. Phys. \textbf{59}, 209 (2007).

\bibitem{KribsApproxPrivacy21} D. W. Kribs, J. Levick, M. Nelson,
R. Pereira, and M. Rahaman,
\href{https://arxiv.org/abs/1911.07326}{``Approximate quasi-orthogonality
of operator algebras and relative quantum privacy,''}
Rep. Math. Phys. \textbf{87}, 167--181 (2021).

\bibitem{BarnumKnill02} H. Barnum and E. Knill,
\href{https://doi.org/10.1063/1.1459754}{``Reversing quantum dynamics with near-optimal quantum and classical fidelity,''}
J. Math. Phys. \textbf{43}, 2097 (2002).

\bibitem{ONeill66} B. O'Neill,
``The fundamental equations of a submersion,''
Michigan Math. J. \textbf{13}, 459 (1966).

\bibitem{CheegerEbin75} J. Cheeger and D. G. Ebin,
\emph{Comparison Theorems in Riemannian Geometry}
(North-Holland, Amsterdam, 1975).

\bibitem{Besse87} A. L. Besse,
\emph{Einstein Manifolds} (Springer, Berlin, 1987).

\bibitem{BaconLidarWhaley99} D. Bacon, D. A. Lidar, and K. B. Whaley,
\href{https://doi.org/10.1103/PhysRevA.60.1944}{``Robustness of decoherence-free subspaces for quantum computation,''}
Phys. Rev. A \textbf{60}, 1944 (1999).

\bibitem{KempeBaconLidarWhaley01} J. Kempe, D. Bacon, D. A. Lidar, and
K. B. Whaley, ``Theory of decoherence-free fault-tolerant universal quantum
computation,'' Phys. Rev. A \textbf{63}, 042307 (2001).

\bibitem{GoodmanWallach} R. Goodman and N. R. Wallach,
\emph{Symmetry, Representations, and Invariants} (Springer, New York, 2009).

\end{thebibliography}
\end{document}